\documentclass{esagnc}

\usepackage{hyperref}
\usepackage{cleveref} 
\usepackage[normalem]{ulem} 
\usepackage{lipsum} 
\usepackage{xspace} 
\usepackage{tikz} 
\usetikzlibrary{arrows.meta, positioning, fit, calc, backgrounds}
\usepackage{subcaption} 
\usepackage{url}
\usepackage{wrapfig}
\usepackage{float}

\newcommand{\astrograd}{\emph{astrograd}\xspace}

\graphicspath{{./images/}}

\title{\fontsize{17.8pt}{20pt}\selectfont astrograd: a modular, differentiable astrodynamics library for massively parallel simulations and code generation}

\author[1,*]{Valentin Preda}
\author[1,2]{Nazar Misyats}
\author[1]{Frederik Markus}
\author[1]{Lorenzo Capra}

\affil[1]{European Space Agency, Keplerlaan 1, Noordwijk 2201 AZ, The Netherlands}
\affil[2]{University of British Columbia, 2329 West Mall, Vancouver, BC V6T 1Z4, Canada}
\affil[*]{Corresponding author: valentin.preda@esa.int}

\authorsInShort{V. Preda et al.}
\copyrgt{European Space Agency}

\begin{document}

\maketitle

\begin{abstract}
We introduce \astrograd, a Python astrodynamics library that combines automatic differentiation, hardware-accelerated parallel execution and embedded code generation with models specific to Guidance, Navigation and Control applications. The library is built around a single idea: assemble a differentiable simulator once from reusable modules, then run it unmodified across many numerical computing backends. Simulators built with \astrograd can be coupled with deep-learning components and executed with massive parallelism on machine-learning frameworks such as JAX, PyTorch or TensorFlow. The same models work directly with CasADi for optimal control and estimation, or can be compiled to embedded code for flight processors. \astrograd ships with validated modules for the orbital environment, rigid body dynamics, ephemerides, frame and time conversions, numerical integration and finite-state machines needed to build sophisticated spacecraft simulators for control system development and verification.
\astrograd is released under a permissive open-source license for the aerospace community, together with representative examples and tutorials covering hardware accelerated robust satellite control design, frequency-domain analysis, re-entry corridor analysis, uncertainty propagation, trajectory optimization and embedded code generation.
\end{abstract}

\begin{figure}[h!]
    \centering
    \begin{subfigure}[t]{0.50\textwidth}
        \centering
        \begin{tikzpicture}
            \node[anchor=south west, inner sep=0] (simimg) at (0,0) {\includegraphics[width=\textwidth]{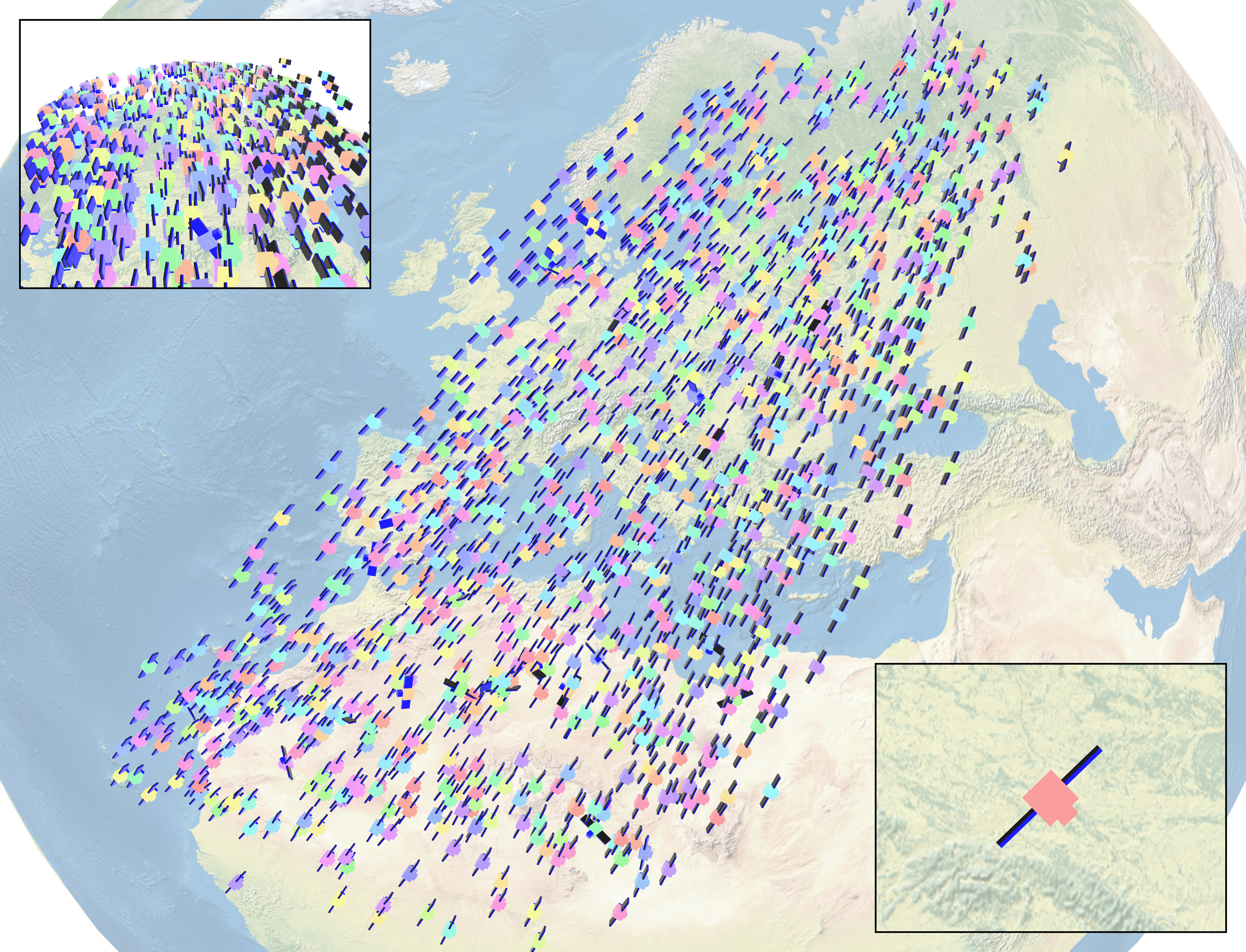}};
            \node[anchor=north east, inner sep=0, draw=black, xshift=-3pt, yshift=-3pt] at (simimg.north east) {\includegraphics[width=0.45\textwidth]{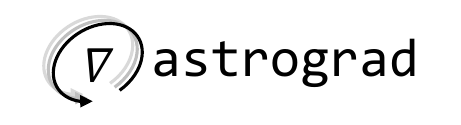}};
        \end{tikzpicture}
        \caption{}
        \label{fig:teaser-sim}
    \end{subfigure}
    \hfill
    \begin{subfigure}[t]{0.475\textwidth}
        \centering
        \resizebox{\textwidth}{!}{%
        \begin{tikzpicture}[
          every node/.style={font=\small},
          hwblock/.style={draw, rounded corners, fill=blue!6, align=center, font=\normalsize},
          fwblock/.style={draw, rounded corners, fill=blue!6, align=center, font=\normalsize},
          coreblock/.style={draw, rounded corners, fill=blue!6, align=center, font=\LAYERFONT},
          wrapbox/.style={draw, rounded corners},
          bgwrap/.style={draw=black, rounded corners, fill=black!6},
          subblock/.style={draw, rounded corners, fill=blue!6, align=center, font=\normalsize},
          appblock/.style={draw, rounded corners, fill=blue!6, align=center, font=\LAYERFONT},
          lbl/.style={font=\scriptsize\itshape},
          arr/.style={-{Latex[length=2mm, width=2mm]}, line width=1.6pt}
        ]

        \def\W{12.0}      
        \def\rowh{0.85}   
        \def\itemrowh{0.55} 
        \def\modrowh{0.6} 
        \def\GAP{0.35cm}      
        \def\TITLEGAP{0.106cm} 
        \def\ROWGAP{0.15cm}    
        \def\INNERYSEP{0.2117cm} 
        \def\LAYERFONT{\normalsize\bfseries} 

        \node[appblock, minimum width=\W cm, minimum height=\rowh cm] (app) at (0,0) {User applications};

        \node[lbl, font=\LAYERFONT, below=\GAP+\INNERYSEP of app] (modtitle) {astrograd module library};
        \coordinate (row1ref) at ($(modtitle.south)-(0,\TITLEGAP)$);
        \node[subblock, minimum width=3.8cm, minimum height=\modrowh cm, text width=3.6cm, anchor=north] (m0) at ($(row1ref)+({-\W/2+4.0*0+2.0},0)$) {Gravity};
        \node[subblock, minimum width=3.8cm, minimum height=\modrowh cm, text width=3.6cm, anchor=north] (m1) at ($(row1ref)+({-\W/2+4.0*1+2.0},0)$) {Atmosphere};
        \node[subblock, minimum width=3.8cm, minimum height=\modrowh cm, text width=3.6cm, anchor=north] (m2) at ($(row1ref)+({-\W/2+4.0*2+2.0},0)$) {Magnetic};
        \node[fit=(m0)(m1)(m2), inner sep=0pt] (row1fit) {};
        \coordinate (row2ref) at ($(row1fit.south)-(0,\ROWGAP)$);
        \node[subblock, minimum width=3.8cm, minimum height=\modrowh cm, text width=3.6cm, anchor=north] (m3) at ($(row2ref)+({-\W/2+4.0*0+2.0},0)$) {Radiation};
        \node[subblock, minimum width=3.8cm, minimum height=\modrowh cm, text width=3.6cm, anchor=north] (m4) at ($(row2ref)+({-\W/2+4.0*1+2.0},0)$) {Finite-state machines};
        \node[subblock, minimum width=3.8cm, minimum height=\modrowh cm, text width=3.6cm, anchor=north] (m5) at ($(row2ref)+({-\W/2+4.0*2+2.0},0)$) {Ephemeris};
        \node[fit=(m3)(m4)(m5), inner sep=0pt] (row2fit) {};
        \coordinate (row3ref) at ($(row2fit.south)-(0,\ROWGAP)$);
        \node[subblock, minimum width=3.8cm, minimum height=\modrowh cm, text width=3.6cm, anchor=north] (m6) at ($(row3ref)+({-\W/2+4.0*0+2.0},0)$) {Math utilities};
        \node[subblock, minimum width=3.8cm, minimum height=\modrowh cm, text width=3.6cm, anchor=north] (m7) at ($(row3ref)+({-\W/2+4.0*1+2.0},0)$) {Lookup tables};
        \node[subblock, minimum width=3.8cm, minimum height=\modrowh cm, text width=3.6cm, anchor=north] (m8) at ($(row3ref)+({-\W/2+4.0*2+2.0},0)$) {Frequency response};
        \begin{pgfonlayer}{background}
        \node[wrapbox, fill=black!6, fit=(modtitle)(m0)(m1)(m2)(m3)(m4)(m5)(m6)(m7)(m8), inner xsep=0.1cm, inner ysep=6pt] (modbox) {};
        \end{pgfonlayer}

        \node[coreblock, minimum width=\W cm, minimum height=\rowh cm, below=\GAP of modbox] (core) {astrograd backend wrapper};

        \node[lbl, font=\LAYERFONT, text width=10.8cm, align=center, below=\GAP+\INNERYSEP of core] (fwtitle) {Automatic differentiation \& hardware acceleration};
        \coordinate (fwrowref) at ($(fwtitle.south)-(0,\TITLEGAP)$);
        \foreach [count=\i from 0] \name in {JAX,PyTorch,TensorFlow,CasADi}{
          \node[fwblock, minimum width=2.8cm, minimum height=\itemrowh cm, anchor=north]
            (fw\i) at ($(fwrowref)+({-\W/2+3.0*\i+1.5},0)$) {\name};
        }
        \begin{pgfonlayer}{background}
        \node[wrapbox, fill=black!6, fit=(fwtitle)(fw0)(fw1)(fw2)(fw3), inner xsep=0.1cm, inner ysep=6pt] (fwbox) {};
        \end{pgfonlayer}

        \node[lbl, font=\LAYERFONT, below=\GAP+\INNERYSEP of fwbox] (hwtitle) {Hardware layer};
        \coordinate (hwrowref) at ($(hwtitle.south)-(0,\TITLEGAP)$);
        \foreach [count=\i from 0] \name in {GPU,CPU}{
          \node[hwblock, minimum width=5.8cm, minimum height=\itemrowh cm, anchor=north]
            (hw\i) at ($(hwrowref)+({-\W/2+6.0*\i+3.0},0)$) {\name};
        }
        \begin{pgfonlayer}{background}
        \node[bgwrap, fit=(hwtitle)(hw0)(hw1), inner xsep=0.1cm, inner ysep=6pt] (hwbox) {};
        \end{pgfonlayer}

        \draw[arr] (app.south) -- (modbox.north);
        \draw[arr] (modbox.south) -- (core.north);
        \draw[arr] (core.south) -- (fwbox.north);
        \draw[arr] (fwbox.south) -- (hwbox.north);

        \end{tikzpicture}%
        }
        \caption{}
        \label{fig:teaser-stack}
    \end{subfigure}

    \caption{\astrograd at a glance: \textbf{(a)} using the library to build high-fidelity spacecraft simulations and execute tens of thousands in parallel on a GPU for modern closed-loop control performance verification; \textbf{(b)} abstract view of the \astrograd computational stack, from user applications down to hardware backends, showing reusable physics/utility modules built on a differentiable core library that retargets across JAX, PyTorch, TensorFlow, and CasADi, and runs unmodified on CPU or GPU hardware.}
    \label{fig:teaser}
\end{figure}
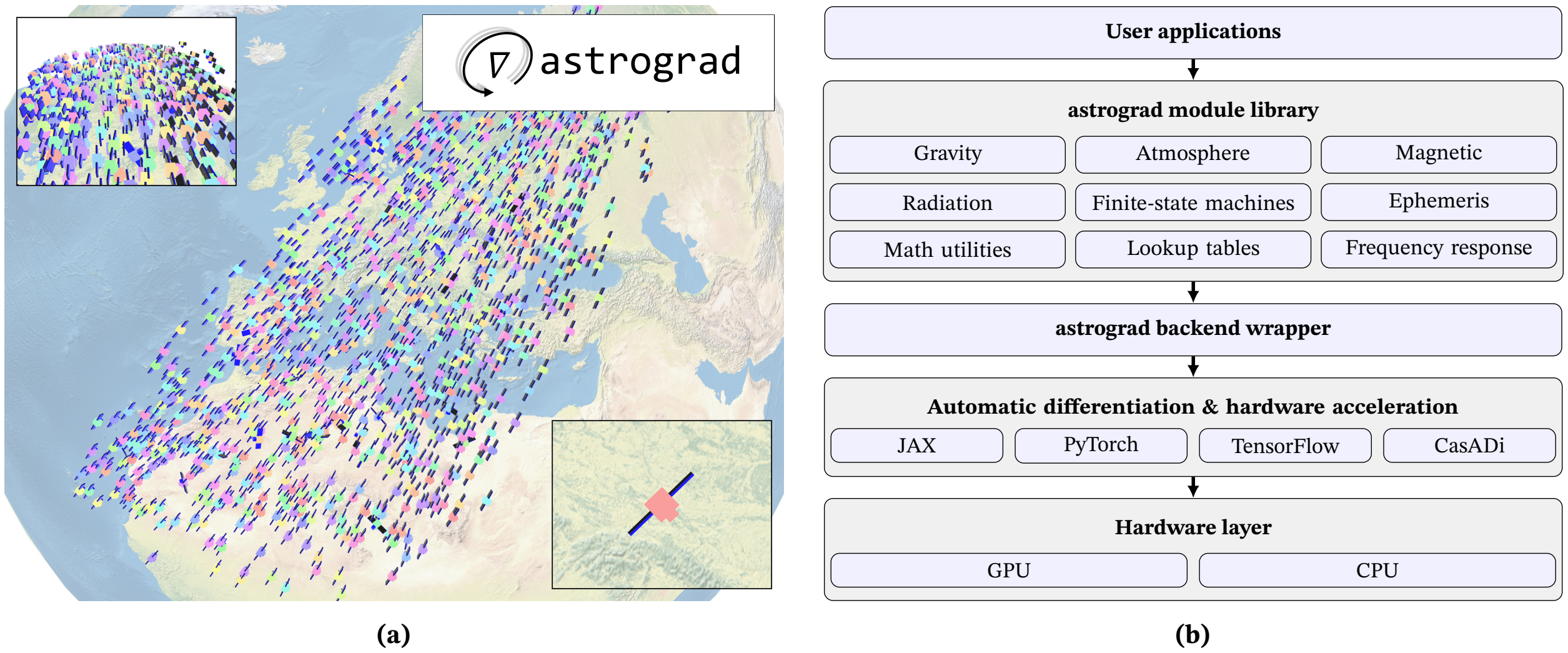

\section{Introduction}

\subsection*{Motivation} 

Astrodynamics simulators are central to model-based spacecraft systems engineering. In the Guidance, Navigation, and Control (GNC) community they underpin design optimization and performance verification, primarily through large-scale Monte Carlo campaigns. Complementary techniques such as Bode, Nyquist, or $\mu$-analysis require a simplified model and serve only for early-stage checks and cannot replace high-fidelity Monte Carlo for comprehensive verification. Monte Carlo, however, converges slowly: each additional order of magnitude of statistical confidence costs roughly two orders of magnitude more runs. Campaigns grow more expensive as simulators gain fidelity and employ control components based on deep learning and embedded optimization, increasing the overall cost of failure-mode search.

The machine learning and high-performance computing ecosystems offer a way forward. Frameworks such as JAX \cite{Bradbury2018JAX:Programs}, PyTorch \cite{Paszke2019PyTorch:Library}, and TensorFlow \cite{abadi2016tensorflow} make GPU accelerators readily accessible and provide automatic differentiation (autodiff). Both of these capabilities have been carried into a new generation of differentiable simulators~\cite{Newbury2024ASimulators}. Beyond raw throughput, differentiability yields exact derivatives of any output with respect to any model parameter. These derivatives can be directly used for gradient-based objective tuning, linearization for frequency-domain analysis, covariance propagation and estimator design, and embedded trajectory optimization.

These techniques are already routine in robotics, yet spacecraft GNC simulators remain overwhelmingly CPU-based, with derivatives still obtained by hand or by finite differences. Robotics simulators that do offer autodiff and GPU execution lack spacecraft environment and dynamics models, and none can export the simulator and control laws as dependency-free C code for flight processors and hardware-in-the-loop testing which is a hard requirement for spacecraft control. 

\textbf{\astrograd} closes this gap. A simulator is defined once, as a differentiable function that advances the closed-loop spacecraft state by one time step, and then runs unmodified on JAX, PyTorch, or TensorFlow for hardware-accelerated, gradient-based design, and on CasADi~\cite{andersson2019casadi} for trajectory optimization and flight code generation. Because every backend shares one model, verification and flight deployment stay consistent by construction.

\subsection*{Background} 

Spacecraft simulation today draws on several tool families that each cover part of what a modern GNC workflow requires, but no single stack covers all aspects. Table~\ref{tab:background-comparison} summarizes the current landscape.

\begin{table}[htbp]
  \centering
  \caption{Capability comparison of some tools relevant to spacecraft GNC design and verification.}
  \label{tab:background-comparison}
  \small
  \begin{tabular}{@{}p{0.38\linewidth}p{0.08\linewidth}p{0.07\linewidth}p{0.105\linewidth}p{0.13\linewidth}p{0.1\linewidth}@{}}
    \hline
    Tool family & Aerospace models & Autodiff & GPU support & Code generation & Open source\\
    \hline
    GMAT\,\cite{conway2010general}, Basilisk\,\cite{kenneally2020basilisk} & Yes & No & No & No & Yes \\
    ASTOS\,\cite{cremaschi2018astos} & Yes & No & No & No & No \\
    GODOT\,\cite{godot_esa}, Orekit\,\cite{maisonobe2010orekit} & Yes & Yes & No & No & Yes\\
    MATLAB/Simulink + Aerospace Toolbox\,\cite{mathworks2026aerospace} & Yes & Partial$^{a}$ & Partial$^{b}$ & Yes & No\\
    CasADi\,\cite{andersson2019casadi} & No & Yes & No & Yes & Yes \\
    MuJoCo\,\cite{todorov2012mujoco}, Isaac Lab\,\cite{mittal2025isaac}, Brax\,\cite{freeman2021brax}, frax\,\cite{Morton2026Frax:JAX} & No & Yes & Yes & No & Yes \\
    \textbf{astrograd} & \textbf{Yes} & \textbf{Yes} & \textbf{Yes} & \textbf{Yes} & \textbf{Yes} \\
    \hline
  \end{tabular}

  \vspace{4pt}
  \footnotesize
  \begin{tabular}{@{}p{0.95\linewidth}@{}}
    $^{a}$\texttt{dlarray} used for automatic differentiation  is not currently wired through Simulink/Aerospace Toolbox block-diagram simulation. \\
    $^{b}$GPU computing and CUDA codegen exist, but the Aerospace Toolbox is not fully supported and it's not possible to easily parallelise an arbitrary Simulink model. \\
  \end{tabular}
\end{table}

The astrodynamics community is well served by mature, validated high-fidelity spacecraft simulation tools. However, at the time of this writing, these are CPU-only and cannot leverage recent modern hardware accelerators for massive parallelism. Furthermore, several of these tools do not expose the derivative of a trajectory, state, or measurement with respect to a design parameter or initial condition for sensitivity calculation or optimization. If a derivative is needed, it would need to be approximated using finite differences, whose cost grows with the number of parameters, or from hand-derived Jacobians that are expensive to maintain and rarely cover the full simulation. Finally, these existing tools cannot export the simulator or control system as C code that is free of external libraries, uses no dynamic memory allocation, and is suitable for execution on flight processors.
GODOT \cite{godot_esa} is an astrodynamics library that has excellent support for mission analysis and flight dynamics problems but currently also lacks GPU support or C code generation.
MATLAB, Simulink, and the Aerospace Toolbox \cite{mathworks2026aerospace} support flight code generation through Embedded Coder. However, Simulink simulations can only be parallelised across CPUs and the automatic differentiation available elsewhere in MATLAB is not wired through Simulink's block-diagram models. Derivatives here still come from finite differences or linearization around a trim point, not from exact differentiation of the full nonlinear model.

On the other hand, machine learning frameworks such as PyTorch \cite{Paszke2019PyTorch:Library} and TensorFlow \cite{abadi2016tensorflow} expose a set of efficient general-purpose low-level GPU functions callable from higher-level Python code. JAX \cite{Bradbury2018JAX:Programs} instead directly translates Python execution graphs into highly-optimized GPU programs on the fly using just-in-time compilation. All these libraries implement automatic differentiation techniques which can compute analytical derivatives relative to any parameter of the program. These tools popularized the development of high-performance hardware-accelerated programs across scientific and engineering communities by allowing users to write code in a user-friendly language.

In parallel, CasADi \cite{andersson2019casadi} is a symbolic computing framework popular for its strong numerical performance in nonlinear optimal control, and it generates embeddable C code. However, it does not ship aerospace-specific models, such as gravity fields, atmosphere, or geomagnetic fields. It also cannot be executed on GPU, so it does not support large Monte Carlo campaigns. The demand for exactly this combination shows up in third-party projects \cite{jeon2024cusadi, jaxadi2024} that aim to export CasADi models to JAX or PyTorch.

The gap between these two families is starting to close, but only for narrow pieces of it. dSGP4 \cite{acciarini2025dsgp4} makes the SGP4 propagator differentiable for gradient-based orbit determination and covariance propagation; jaxsgp4 \cite{priestley2026jaxsgp4} reimplements SGP4 in JAX and propagates an entire mega-constellation on a GPU roughly 1500 times faster than a C++ baseline. Both show that automatic differentiation and GPU parallelism pay off for spacecraft applications, but both cover a single algorithm, not a simulator: neither includes force models, attitude dynamics, sensors, or a path to generate flight code.

Outside aerospace, the same combination of automatic differentiation plus GPU execution is now routine for physics simulation. MuJoCo's MJX \cite{todorov2012mujoco}, Isaac Lab \cite{mittal2025isaac}, Brax \cite{freeman2021brax}, and frax \cite{Morton2026Frax:JAX} all simulate thousands of rigid-body systems in a differentiable manner on a single GPU. However, none of these tools include spacecraft-specific environmental physics or can generate C code for flight processors. Beyond rigid-bodies, frameworks such as Taichi \cite{taichilang}, WARP \cite{nvidiaWarp} and Mitsuba \cite{jakob2022mitsuba3} are references for massively parallel simulations and optimization problems involving soft bodies, fluid dynamics, and light transport.

To the best of our knowledge, \astrograd is the first framework that combines aerospace-specific modelling, automatic differentiation, GPU execution, and flight code generation.

\subsection*{Main Contributions}

The main contributions of this work are as follows.

\begin{itemize}
    \item \textbf{One model, multiple numerical backends.} \astrograd is a Python library built around a backend-agnostic array core: the same function, written once, runs unmodified on NumPy, JAX, PyTorch, TensorFlow, or CasADi. A spacecraft simulator can therefore move between hardware-accelerated, differentiable execution and symbolic optimization or code generation without rewriting the model.

    \item \textbf{A reusable, graded-fidelity module library for spacecraft simulation.} Time systems, reference frames, attitude kinematics, environment models (gravity, atmosphere, geomagnetic field, radiation pressure, eclipse), and ephemerides are provided as backend-agnostic functions, each available at multiple fidelity levels so a user can trade accuracy for throughput without changing interfaces.

    \item \textbf{Open-source with extensive use-case examples and documentation.} Our Python library is open-source with and extensive documentation accompanied by multiple examples demonstrating how to implement simulators for real-world use cases, including: satellite attitude control, frequency analysis, local entry corridor analysis and trajectory optimization. We demonstrate how \astrograd significantly outperforms existing tools even on a consumer-grade computer.
\end{itemize}


\section{Design}
\label{section:design}

At its core, \astrograd is a matrix-oriented Python library that provides backend-agnostic functions implementing mathematical models independently of the computational framework used to execute them. Its interface roughly follows NumPy's naming and usage conventions and includes common mathematical operations such as transcendental functions, linear algebra, and interpolation routines. \astrograd exposes an \texttt{Array} type which wraps arrays and tensors from NumPy, JAX, PyTorch, TensorFlow, and CasADi while retaining interoperability with the native functions of these libraries. To maintain a uniform representation across the different backends, \astrograd restricts its array model to 2D matrices. This common abstraction allows the \astrograd functions to be used seamlessly with JAX, PyTorch or Tensorflow for hardware accelerated and differentiable computations, and evaluated on CasADi symbols to quickly set up optimization problem or generate C code for usage on embedded targets. Autodiff is available through a \texttt{jacobian} function wrapping around each backend's autodiff utilities.

On top of the array core, \astrograd ships an initial library of building blocks that recur in almost every spacecraft simulation. The library is
organized into thematic modules (Table~\ref{tab:modules}), each a small
collection of pure functions that consume and return \texttt{Array} values. These can
therefore be freely combined into a state-propagation step function executable on any
backend. Wherever a physical effect admits several levels of fidelity, \astrograd provides a graded family of well-validated models ranging from closed-form approximations to
highly-accurate implementations. 

\begin{table}[htbp]
  \caption{Catalogue of \astrograd library modules.}
  \label{tab:modules}
  \centering
  \small
  \begin{tabular}{@{}p{0.12\linewidth}p{0.20\linewidth}p{0.61\linewidth}@{}}
    \hline
    Module & Scope & Representative contents \\
    \hline
    \path{time}        & Time systems & Julian date and epoch conversions, Julian centuries, calendar date, Greenwich mean sidereal time. \\
    \path{coordinates} & Frames \& elements & Classical orbital elements $\leftrightarrow$ Cartesian state; ECI/ECEF, ENU, RTN, geodetic (LLA), az/el and spherical conversions; elementary axis rotations. \\
    \path{attitude}    & Rotations \& rigid-body & Quaternion algebra and conversions to DCM, MRP, CRP and axis--angle; attitude error metrics; quaternion kinematics and Jacobian; rigid-body dynamics with stored (wheel) momentum. \\
    \path{environment} & Environmental models & Gravity (point mass, $J_2$, zonal, full spherical harmonics, third body, gravity-gradient torque); atmosphere (piecewise-exponential, Harris--Priester) with cannonball and panel drag; geomagnetic field (tilted dipole, IGRF); solar radiation pressure (cannonball, panel); cylindrical and conical eclipse. \\
    \path{celestial}   & Ephemerides & Analytic Sun and Moon vectors, mean-element planetary positions, JPL SPK/DE kernel evaluation, star-catalogue loading with proper-motion propagation. \\
    \path{mathutils}   & Numerical tools & Chebyshev series, spherical interpolation, normalised associated Legendre functions and utilities for frequency-response / Bode analysis of state-space systems. \\
    \path{integrators} & Time stepping & Fixed-step and adaptive Runge--Kutta with dense output. \\
    \path{fsm}         & Mode logic & Trace-safe finite-state machine with prioritised guarded transitions for mode and phase management. \\
    \path{tree}        & State packing & Flatten/unflatten utilities mapping structured simulation state to and from the flat vector consumed by the integrator. \\
    \path{constants}   & Reference data & Physical constants for the Earth, Moon, Mars and Sun, and unit conversions. \\
    \hline
  \end{tabular}
\end{table}

\begin{figure}[htb]
  \centering
  \begin{subfigure}[t]{0.495\textwidth}
    \centering
    \includegraphics[width=\textwidth]{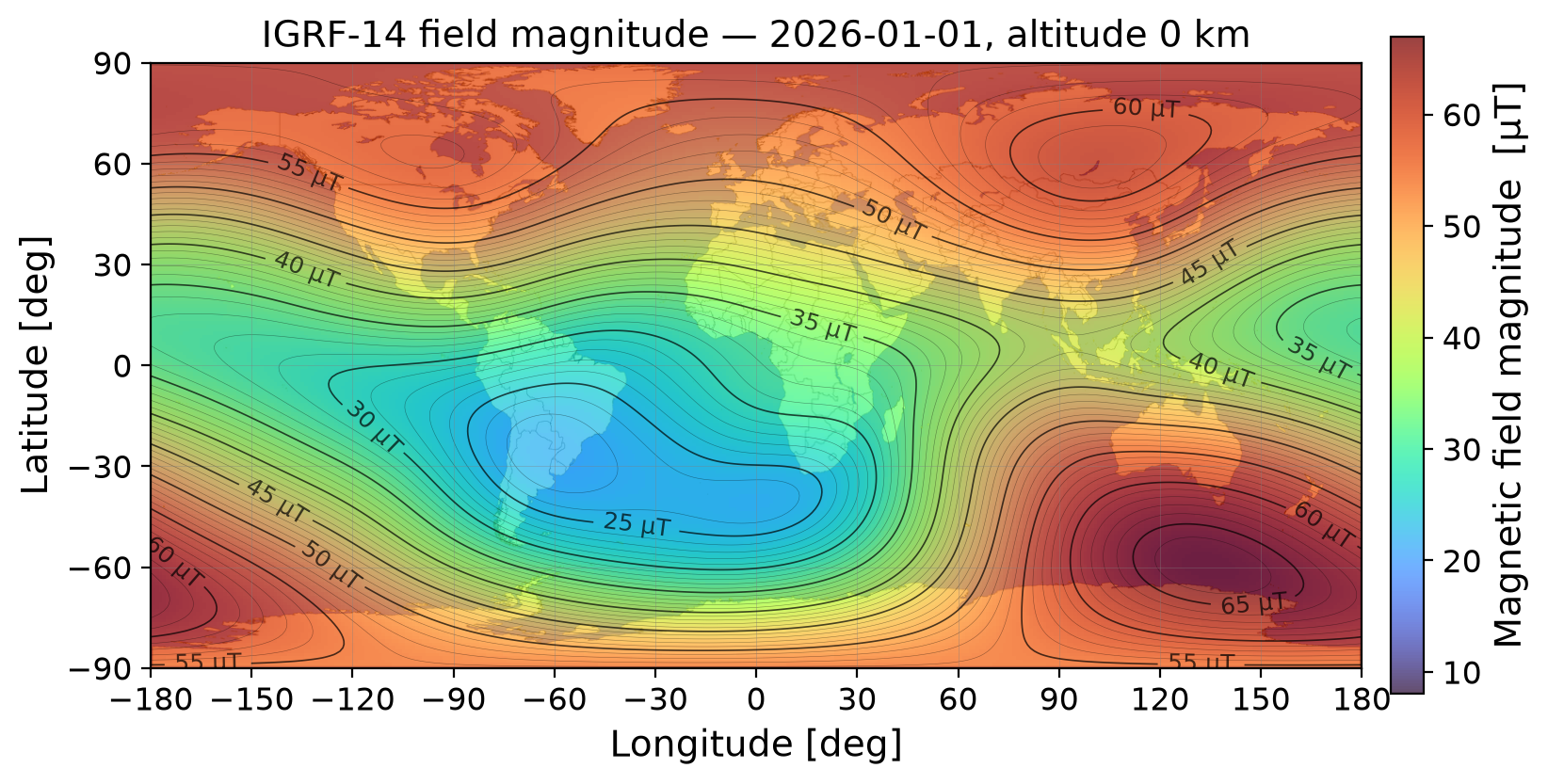}
  \end{subfigure}
  \hfill
  \begin{subfigure}[t]{0.495\textwidth}
    \centering
    \includegraphics[width=\textwidth]{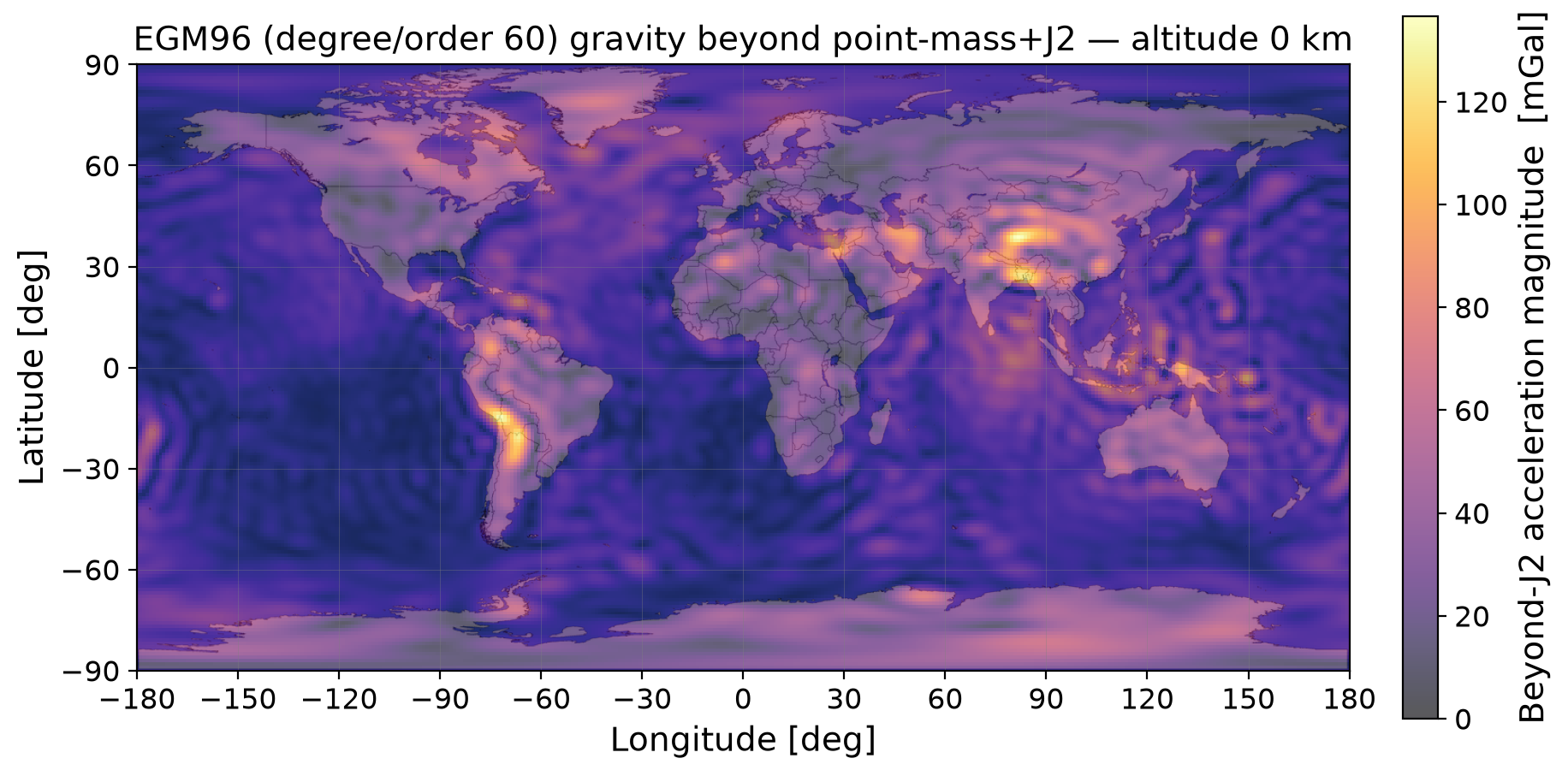}
  \end{subfigure}
  \caption{Differentiable IGRF-14 magnetic field and EGM96 gravity models implemented in \astrograd.}
  \label{fig:spherical_harmonic_model_plots}
\end{figure}

The graded-fidelity approach is most visible in \path{environment}. The
gravitational field, for instance, ranges from a one-line point-mass
acceleration through the $J_2$ and zonal truncations to a fully normalised
spherical-harmonic synthesis whose coefficients are read from ICGEM
\texttt{.gfc} files. Likewise, the geomagnetic field spans from a tilted dipole to
the full IGRF model loaded from \texttt{.shc} coefficient files. \Cref{fig:spherical_harmonic_model_plots} shows a plot of these two differentiable models evaluated at sea level. Aerodynamic and radiation-pressure loads are available in both cannonball and multi-panel form. Ephemerides follow the same pattern, from low-cost analytic Sun and Moon
vectors to Chebyshev evaluation of JPL SPK/DE kernels. The remaining modules provide the connective utilities to build a proper simulator. The integrators take fixed or adaptive steps and give continuous
dense output for event detection and sensor sampling. Mode logic
is expressed with the \path{fsm} module and the control-flow primitives of the
core (\texttt{cond}, \texttt{switch}, \texttt{select}). Finally, \path{tree}
can be used to pack and unpack collections of \texttt{Array}s nested in Python's lists, tuples or dictionaries into flat vectors for integrator steps or C code generation.
\section{Case studies}
\label{section:case_studies}
This section demonstrates \astrograd across the GNC design lifecycle: massively parallel Monte Carlo verification, gradient-based frequency-domain and covariance analysis, population-based and gradient-based design optimization, and flight code generation.
All examples ran on the same machine equipped with an Intel i9-13900K CPU paired with an NVIDIA RTX 3070 GPU, showing that \astrograd delivers significant performance gains on modest consumer hardware.

\subsection{Hardware accelerated time-domain simulations}
\label{section:case_studies:satellite}

This example aims to demonstrate how \astrograd can be used to accelerate the control system design and verification process through hardware accelerated massively parallel simulations and gradients computed using automatic differentiation. While this example focuses on the control verification of a CubeSat equipped with typical sensors and actuators, the same concepts can be applied to wide variety of other GNC scenarios. We show how the module library (described in \cref{section:design}) can be used to quickly assemble complex spacecraft simulators and also detail how we can interface with other aerospace engineering tools such as Simulink through C code generation. For a full overview of the values of the various constants and the detailed implementation of the models, the reader is invited to explore the source code of the example provided with the library.

\subsubsection{Implementing a satellite simulator in astrograd}
\label{subsec:simulator overview}
We consider a spacecraft with the orbital state $(\mathbf{r}, \mathbf{v}) \in \mathbb{R}^3 \times \mathbb{R}^3$ propagated in the Earth-Centered Inertial (ECI) frame using
\begin{equation}
    \dot{\mathbf{v}} = \mathbf{a}_{\text{grav}}
    + \mathbf{a}_{\text{drag}}
    + \mathbf{a}_{\text{srp}} + \mathbf{a}_{\text{alb}}
    + \mathbf{a}_{\text{3rd}}
    + \mathbf{a}_{\text{dist}},
    \label{ref:dynamics}
\end{equation}
where $\mathbf{a}_{\text{grav}}$ is an EGM96 spherical-harmonic gravity field truncated to order $4$; the drag acceleration $\mathbf{a}_{\text{drag}}$ and radiation-pressure forces are evaluated as a sum over a triangulated panel mesh of the spacecraft bus and solar arrays. Drag is computed based on the velocity relative to a co-rotating Harris-Priester atmosphere model. Acceleration from Solar and Earth albedo radiation pressure ($\mathbf{a}_{\text{srp}}$ and $\mathbf{a}_{\text{alb}}$) are scaled by a conical eclipse (shadow) function $\nu \in [0,1]$. The acceleration $\mathbf{a}_{\text{3rd}}$ sums Sun and Moon point-mass third-body perturbations based on simplified ephemeris models. Finally $\mathbf{a}_{\text{dist}}$ is a random acceleration representing unmodelled forces.

The rotational state is described with $(\mathbf q, \boldsymbol\omega, \mathbf h_w) \in \mathbb{R}^{4} \times \mathbb{R}^{3} \times \mathbb{R}^{4}$ (scalar-first body-to-inertial quaternion, body angular rate, momentum stored in each of the 4 reaction wheels) and evolves as
\begin{align}
    \dot{\mathbf q} &= \frac{1}{2}\, \mathbf q \otimes \begin{bmatrix}0\\ \boldsymbol\omega\end{bmatrix}, &
    \mathbf I \dot{\boldsymbol\omega} &= \big(\mathbf I \boldsymbol\omega + \mathbf h_{\text{stored}}\big) \times \boldsymbol\omega + \boldsymbol\tau_{\text{actuation}} + \boldsymbol\tau_{\text{external}}, &
    \dot{\mathbf h}_w &= \boldsymbol\tau_{\text{rw}} - \boldsymbol\tau_{\text{friction}}(\mathbf h_w)
    \label{eq:rot_dynamics}
\end{align}
where $\mathbf I$ is the (true, dispersed) principal inertia tensor, $\mathbf h_{\text{stored}} = J_{\text{rw}}\mathbf h_w$ maps per-wheel momentum through the (dispersed) wheel-mounting Jacobian, $\boldsymbol\tau_{\text{actuation}} = \boldsymbol\tau_{\text{mtq}} - \boldsymbol\tau_{\text{rw}} + \boldsymbol\tau_{\text{friction}}(\mathbf h_w)$ combines magnetorquer, reaction wheel motor torque ($\boldsymbol\tau_{\text{rw}}$), and Stribeck/Coulomb/viscous bearing-friction torques, and $\boldsymbol\tau_{\text{external}}$ sums gravity-gradient torque, residual-dipole torque against the IGRF field (truncated to 4th order), the panel-mesh aerodynamic ($\boldsymbol\tau_{aero}$), SRP ($\boldsymbol\tau_{srp}$), and albedo ($\boldsymbol\tau_{alb}$) torque components (about a dispersed center-of-mass offset), and random torques accounting for unmodelled torques.

~\\
\noindent
\textbf{Attitude control} is achieved through a three-mode finite-state machine running at 1 Hz.
\begin{itemize}
    \item \textbf{Detumbling} uses a B-dot law that commands a magnetorquer dipole $\mathbf m_{\text{cmd}} = -k_{\text{bdot}}\, \dot{\mathbf B}_{\text{meas}}$ opposing the finite-differenced, magnetometer-sensed field, saturated to the actuator limit.
    \item \textbf{Sun pointing and nominal mode} both track an attitude error $\mathbf e$ through the same cascaded control architecture. Sun pointing drives a fixed body axis toward the Sun direction measured by Sun sensors. Nominal mode instead drives the star-tracker-measured attitude toward a nadir-pointing target built from the local orbital frame reconstructed from GNSS position/velocity measurements. In both modes, the outer loop is a proportional law on the pointing error $\mathbf{e} \in \mathbb{R}^3$ whose output is a rate setpoint $\boldsymbol\omega_{\text{cmd}} = k_{\text{slew}}\,\mathbf e$ saturated to a slew-rate limit $\omega_{\max}$. The inner loop tracks the rate setpoint with a rate-feedback law, $\boldsymbol\tau_{\text{cmd}} = k_{\text{rate}}\, \mathbf I_{\text{model}}\,(\boldsymbol\omega_{\text{cmd}} - \boldsymbol\omega_{\text{meas}})$, where $\mathbf I_{\text{model}}$ is the controller's nominal inertia estimate and $\boldsymbol\omega_{\text{meas}}$ is the gyro sensed rate. $\boldsymbol\tau_{\text{cmd}}$ is then allocated across the reaction-wheel array through the nominal wheel-mounting Jacobian pseudoinverse. Concurrently in both modes, a continuous magnetic desaturation loop estimates net stored wheel momentum from encoder readings and commands an opposing torque $\boldsymbol\tau_{\text{desat}}$ through the magnetorquers, $\mathbf m_{\text{cmd}} = (\mathbf B_{\text{meas}} \times \boldsymbol\tau_{\text{desat}})/|\mathbf B_{\text{meas}}|^2$, projecting the desired torque onto the torques achievable perpendicular to the sensed field.
\end{itemize}

Mode transitions are driven purely by sensed body rate and dwell time: detumbling hands off to Sun pointing once the rate drops below a low threshold; Sun pointing hands off to nominal mode after a minimum dwell at low rate. Rates above a threshold trigger fault recovery back to detumbling from either control mode.

\begin{figure}[htbp]
\centering
\resizebox{\textwidth}{!}{%
\begin{tikzpicture}[
  node distance=0.85cm and 1.1cm,
  block/.style={draw, rounded corners, fill=blue!6, inner sep=5pt, align=center, font=\small},
  arr/.style={-{Latex[length=2.2mm]}, thick},
  lbl/.style={font=\small, align=center}
]

\node[block, minimum height=1.6cm, label={above:{\small Policy / Controller step}}] (pol)
      {$(\mathbf u_k,\mathbf s_{k+1}) = \texttt{policy\_step}(\mathbf y_k,\mathbf s_k)$};

\node[lbl, left=0.8cm of pol.west, yshift=0.5cm] (yk_lbl) {$\mathbf y_k$\\{\small observation}};
\node[lbl, left=0.8cm of pol.west, yshift=-0.5cm] (sk_lbl) {$\mathbf s_k$\\{\small controller state}};
\draw[arr] (yk_lbl.east) -- ($(pol.west)+(0,0.5cm)$);
\draw[arr] (sk_lbl.east) -- ($(pol.west)+(0,-0.5cm)$);

\node[block, right=1.3cm of pol, minimum height=1.6cm,
      label={above:{\small Physics step ($N$ sub-steps using RK4)}}] (phys)
      {$\mathbf x_{k,j+1}=\texttt{physics\_step}(\mathbf x_{k,j},\mathbf u_k,\mathbf w_{k,j})$\\[2pt]
       {\scriptsize $\mathbf x_{k,0}=\mathbf x_k,\ j=0,\dots,N{-}1,\ \ \mathbf x_{k+1}=\mathbf x_{k,N}$}};

\draw[arr] (pol.east) -- (phys.west) node[lbl, midway, above=2pt] {$\mathbf u_k$\\{\small action}};

\node[block, right=1.8cm of phys, minimum height=1.6cm,
      label={above:{\small Observation / Measurement}}] (obs)
      {$\mathbf y_{k+1} = \texttt{observe}(\mathbf x_{k+1},\mathbf v_k)$};

\coordinate (xk1_mid) at ($(phys.east)!0.5!(obs.west)$);
\draw[arr] (phys.east) -- (obs.west) node[lbl, midway, above=2pt] {$\mathbf x_{k+1}$\\{\small plant state}};

\node[fit=(pol)(phys)(obs), inner sep=0pt] (tightfit) {};
\draw[dashed, rounded corners] ($(tightfit.south west)+(-0.4cm,-0.4cm)$) rectangle ($(tightfit.north east)+(0.25cm,0.6cm)$);
\coordinate (wraptop) at ($(tightfit.north)+(0,0.6cm)$);
\coordinate (wrapbot) at ($(tightfit.south)+(0,-0.4cm)$);
\node[lbl, above=2pt of wraptop] {\small\textbf{Closed-loop step}};

\draw[arr] (obs.east) -- ++(0.7cm,0) node[lbl, right=1pt] {$\mathbf y_{k+1}$\\{\small observation}};

\coordinate (botrail) at ($(wrapbot)+(0,-0.3cm)$);

\coordinate (sk1_pt) at (pol.south);
\draw[arr] (sk1_pt) -- (sk1_pt |- botrail) node[lbl, pos=1, below=1pt] {$\mathbf s_{k+1}$\\{\small controller state}};

\coordinate (xk_pt) at ($(phys.south west)+(0.5cm,0)$);
\draw[arr] (xk_pt |- botrail) -- (xk_pt) node[lbl, pos=0, below=1pt] {$\mathbf x_k$\\{\small plant state}};

\coordinate (wk_pt) at ($(phys.south east)+(-0.6cm,0)$);
\draw[arr] (wk_pt |- botrail) -- (wk_pt) node[lbl, pos=0, below=1pt] {$[\mathbf w_{k,0},\dots,\mathbf w_{k,N-1}]$\\{\small process noise at every substep}};

\coordinate (vk_pt) at (obs.south);
\draw[arr] (vk_pt |- botrail) -- (vk_pt) node[lbl, pos=0, below=1pt] {$\mathbf v_k$\\{\small sensor noise}};

\draw[arr] (xk1_mid) -- (xk1_mid |- botrail);

\end{tikzpicture}%
}
\caption{Computational graph used to propagate one simulation step in the satellite example}
\label{fig:gnc-comp-graph}
\end{figure}
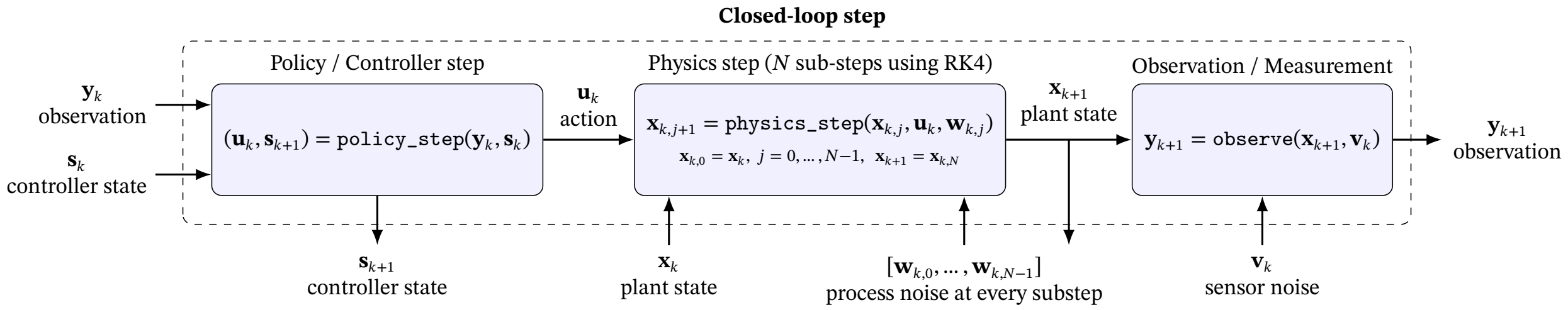

The physical dynamics and controllers are implemented using \astrograd library functions organized based on the generic achitecture shown in \cref{fig:gnc-comp-graph}. The control law (called \texttt{policy\_step}) runs once per cycle $T_s = 1$ sec mapping current observation $\mathbf y_k$ and controller state $\mathbf s_k$, to actuator action $\mathbf u_k$ and next controller state $\mathbf s_{k+1}$.
The function \texttt{physics\_step} implements the continous dynamics from \cref{eq:rot_dynamics} using the corresponding library modules then integrates the plant dynamics across $N=2$ substeps using a fourth-order Runge-Kutta (RK4) integrator at the finer rate $\Delta t = T_s/N$ with $\mathbf u_k$ held constant. An independent process-noise $\mathbf w_{k,j}$ is injected into the physics step to simulate random external forces and torques. The sub-stepping ensures that the physical simulations covers frequencies above the Nyquist frequency of the controller.
Finally \texttt{observe} maps the resulting state $\mathbf x_{k+1}$ and sensor noise $\mathbf v_k$ to the next observation $\mathbf y_{k+1}$. Finally $\mathbf y_{k+1}$ and $\mathbf s_{k+1}$ close the loop into the next cycle's \texttt{policy\_step} call.

\subsubsection{Monte-Carlo campaign}
\label{sec:hw-batched-sim}

With the closed-loop step function implemented in \astrograd, it it possible to execute it in parallel to verify the closed-loop performance. We used JAX to parallelize both simulator initialization and the simulator step function. 

\begin{figure}[htbp]
  \centering
  \includegraphics[width=\textwidth]{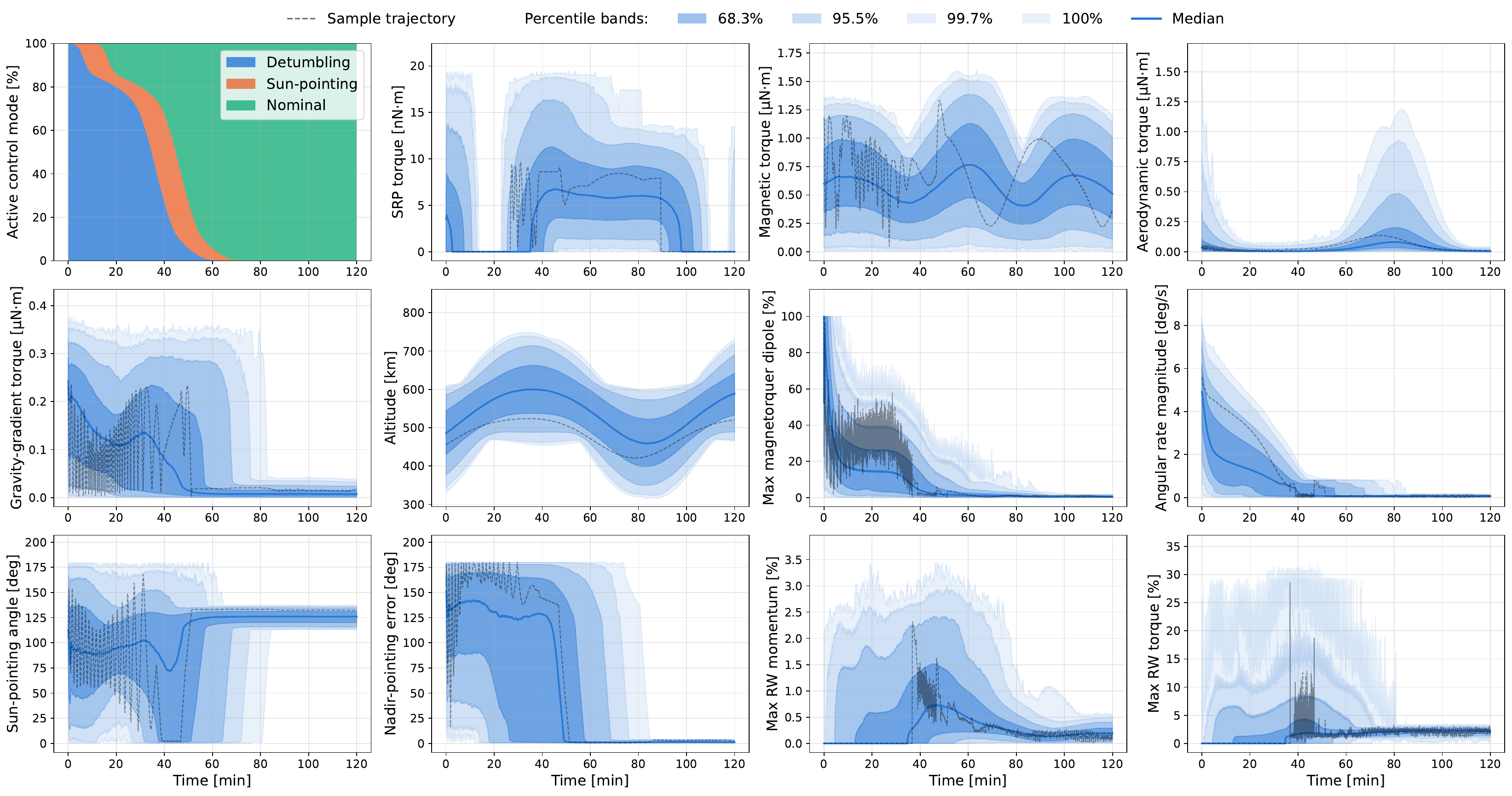}
  \caption{Monte Carlo verification across 10 000 high-accuracy closed-loop satellite simulations across 7200 controller steps (two hours of simulated time) executed in parallel on an Nvidia GeForce RTX 3070 GPU in under 2 minutes. The simulation uses a 2 Hz frequency to propagate the physics and 1 Hz for the controller. Shaded bands are the statistical percentile levels around the median. The dashed line signal is one sample from the simulation campaign.}
  \label{fig:leo-verification-summary}
\end{figure}

Each trial disperses the initial condition and the physical parameters: the orbit is drawn from a near-circular, low-Earth-orbit band with randomized inclination and RAAN; the attitude is uniform on the unit sphere and the body rates are uniform per axis, representative of a post-deployment tumble. Physical parameters are that are perturbed about their nominal values include the drag coefficient, per-axis principal inertia scaling and principal-axis tilt, residual magnetic dipole and center-of-mass offset. Each reaction-wheel axis is given a random misalignment relative to the controller's nominal model, and the magnetometer, Sun-sensor, gyro, and star-tracker biases are fixed per trial but randomized within their calibration bounds. \Cref{fig:leo-verification-summary} shows the results of the Monte Carlo campaign including statistical bounds on each of the signals. A sample of the simulation is included so that the evolution through each of the spacecraft modes is clearly visible for one run. \textbf{Using hardware acceleration on GPU, the entire Monte Carlo campaign of 10 000 simulations was executed in 2 minutes}. 

\begin{figure}[htbp]
    \centering
    \begin{minipage}[t]{0.48\textwidth}
        \vspace{0pt}
        \caption{
            Performance scalability results: throughput (closed-loop steps per second) versus the number of parallel simulations, on a 24-core CPU and an Nvidia RTX 3070 GPU. On the CPU, throughput rises with batch size only up to about 20~000 simultaneous simulations, then plateaus and declines as the fixed compute and memory bandwidth of the CPU are saturated. Below 400 parallel simulations, this CPU outperforms the GPU due to its higher clock-speed and more optimized double precision calculations. However, the GPU's much larger number of parallel execution units keeps throughput scaling well past the CPU plateau, reaching roughly $10\times$ the CPU's peak throughput at the largest batch tested, $10^6$ simulations. Performance on more modern GPUs with significantly higher memory and processing power is expected to scale much further.
        }
        \label{fig:batch-throughput-benchmark}
    \end{minipage}
    \hfill
    \begin{minipage}[t]{0.495\textwidth}
        \vspace{0pt}
        \centering
        \includegraphics[width=\linewidth]{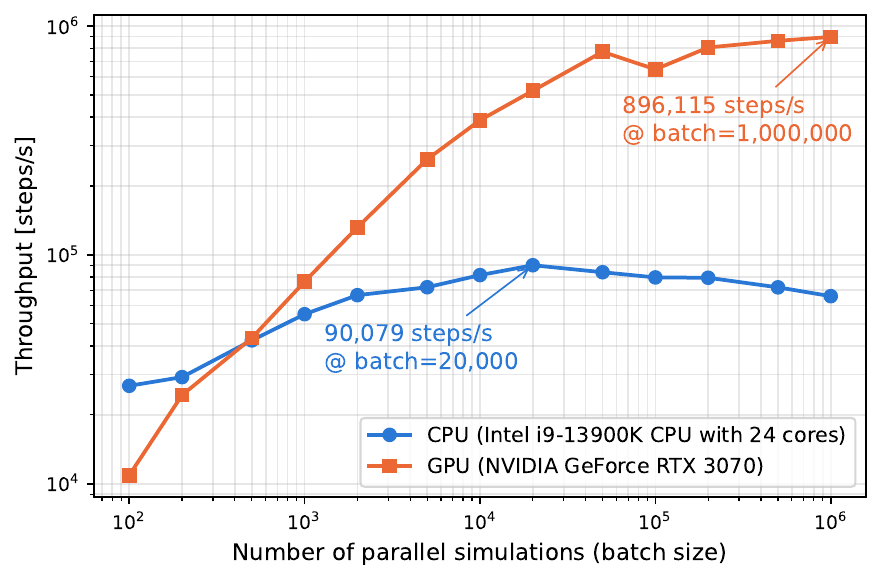}
    \end{minipage}
\end{figure}

To better understand the performance scalability and the differences between standard parallel execution on CPU and hardware acceleration on GPU, we ran different numbers of parallel simulations and computed the overall throughput in terms of number of closed-loop steps executed per second. To speed up the analysis, the simulation duration has been reduced to only 100 closed-loop steps. \Cref{fig:batch-throughput-benchmark} outlines the results, demonstrating that on a consumer GPU, the throughput performance can be increased by an order of magnitude compared to parallel execution on CPU, and statistical verification of spacecraft closed-loop performance can be significantly accelerated, enabling a new generation of GNC design capabilities.

\subsubsection{C code generation and interfacing with Simulink}

\begin{figure}[htb]
    \centering
    \includegraphics[width=\textwidth]{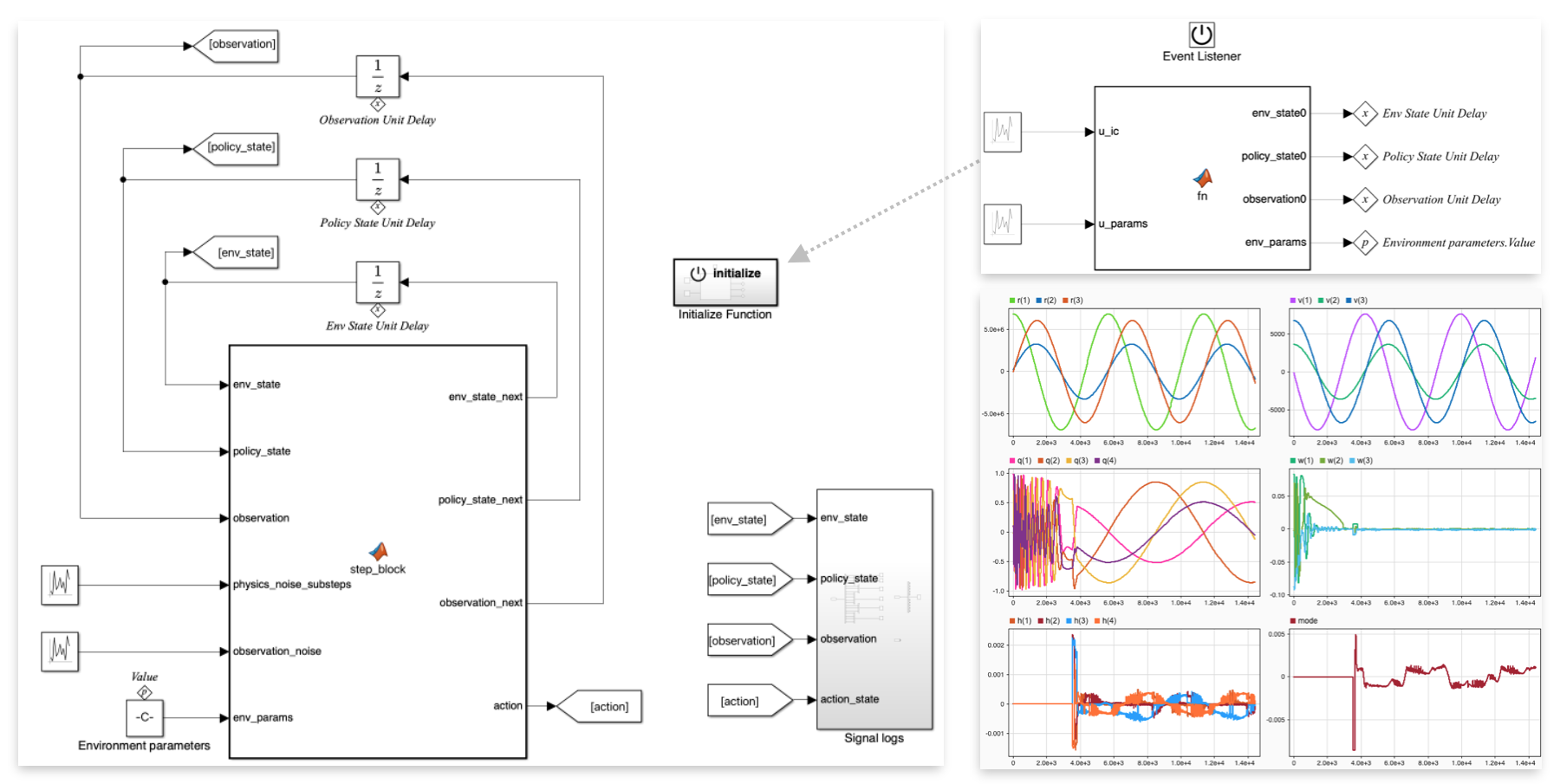}
    \caption{Example of a Simulink model that uses C code generated from \astrograd functions using the CasADi backend.  In this case, one \astrograd function is used propagate one step of the closed-loop while a second \astrograd function within an initialization block is used to map an array of uniform random numbers to physical parameters and initial values for the physical environment and the controller. Calls to the C code are performed using \emph{coder.ceval} from within a corresponding MATLAB Function block.}
    \label{fig:simulink}
\end{figure}

We demonstrate how models implemented with \astrograd can be easily interfaced with other aerospace design tools such as MATLAB/Simulink using C code generation. \Cref{fig:simulink} shows an example of how an \astrograd function representing the propagation of the closed-loop dynamics of the satellite can be wrapped in a Simulink "MATLAB Function" block model together with the corresponding initialization code to perform simulation campaigns with dispersed initial conditions or physical parameters.
Besides importing the full closed-loop step propagator, one could also use the \astrograd library to generate separate C functions for the dynamics, controller or other modules in an astrodynamic model.

\subsection{Hardware accelerated frequency domain analysis}
\label{sec:freq-domain-analysis}

Beyond time domain simulations, \astrograd can also be used to perform hardware accelerated frequency domain analysis around certain operating points for robust design and verification of the spacecraft control system. Using the fact that gradients through complex \astrograd functions can be efficiently computed using automatic differentiation, the non-linear closed-loop simulation step function (outlined in \cref{fig:gnc-comp-graph}) can be used to extract a local state-space model around a fixed operating condition, with no separate linear model to derive or maintain as in classical robust control (ex: LFT models used for mu or IQC analysis). 

For the satellite case study introduced in \cref{section:case_studies:satellite}, the frequency domain analysis starts with defining the uncertain physical parameter vector $\boldsymbol\theta$, composed of inertia scale \& tilt, wheel-mounting tilt, residual dipole, sensor biases, drawn once per Monte Carlo trial by the same sampling function as the batched rollouts above. Around a nadir-pointing trim state one closed-loop simulation step is described with the pair of maps
\begin{equation}
  \mathbf x_{k+1} = \mathrm{step}(\mathbf x_k, \mathbf u_k,\boldsymbol\theta),
  \qquad
  \mathbf y_k = \mathrm{output}(\mathbf x_k, \mathbf u_k,\boldsymbol\theta),
  \label{eq:closed-loop-step}
\end{equation}
with state $\mathbf x_k = [\boldsymbol\sigma,\,\boldsymbol\omega,\,\mathbf h_w] \in \mathbb R^{10}$ (attitude as modified Rodrigues parameters $\boldsymbol\sigma$, body rate $\boldsymbol\omega$, per-wheel stored momentum $\mathbf h_w$). Attitude is carried as $\boldsymbol\sigma$ rather than the redundant quaternion $\mathbf q$ to avoid spurious poles at the origin. The input signal $\mathbf u_k = \boldsymbol\tau_{\text{ext}} \in \mathbb R^3$ the external disturbance torque and output $\mathbf y_k = \boldsymbol\omega_k \in \mathbb R^3$ the body rate are chosen for the analysis. 

Around the trim point, for small perturbations $\delta\mathbf x_k, \delta\mathbf u_k, \delta\mathbf y_k$, the closed-loop step is linearized to a discrete-time LTI system with state-space matrices $(\mathbf A,\mathbf B,\mathbf C,\mathbf D)$, which are functions of the uncertain parameters $\boldsymbol\theta$.
\begin{equation}
  \delta\mathbf x_{k+1} = \mathbf A(\boldsymbol\theta)\,\delta\mathbf x_k + \mathbf B(\boldsymbol\theta)\,\delta\mathbf u_k,
  \qquad
  \delta\mathbf y_k = \mathbf C(\boldsymbol\theta)\,\delta\mathbf x_k + \mathbf D(\boldsymbol\theta)\,\delta\mathbf u_k,
  \label{eq:linear-ss}
\end{equation}
where the matrices are defined as the Jacobians of the non-linear maps in \eqref{eq:closed-loop-step},
\begin{align}
  \mathbf A(\boldsymbol\theta) &= \frac{\partial \mathbf x_{k+1}}{\partial \mathbf x_k} \in \mathbb R^{10\times10}, &
  \mathbf B(\boldsymbol\theta) &= \frac{\partial \mathbf x_{k+1}}{\partial \mathbf u_k} \in \mathbb R^{10\times3}, &
  \mathbf C(\boldsymbol\theta) &= \frac{\partial \mathbf y_k}{\partial \mathbf x_k} \in \mathbb R^{3\times10}, &
  \mathbf D(\boldsymbol\theta) &= \frac{\partial \mathbf y_k}{\partial \mathbf u_k} \in \mathbb R^{3\times3}.
  \label{eq:jacobians}
\end{align}
These matrices are immediately obtained using automatic differentiation provided by \astrograd.
The magnitude and phase of the linearized dynamical system at a frequency $\omega$ can then computed from the frequency response matrix $\mathbf G = \mathbf C \bigl(e^{j\omega T_s}\mathbf I - \mathbf A\bigr)^{-1}\mathbf B + \mathbf D$. Similarly, the dynamics \& stability of the system can be determined using the pole locations calculated as the eigenvalues $\boldsymbol\lambda = \operatorname{eig}\mathbf A$. The \astrograd library implements the necessary functions to compute the real and complex part $G$ on all backends while the eigenvalue calculation require a separate function call from a suitable machine learning framework. 

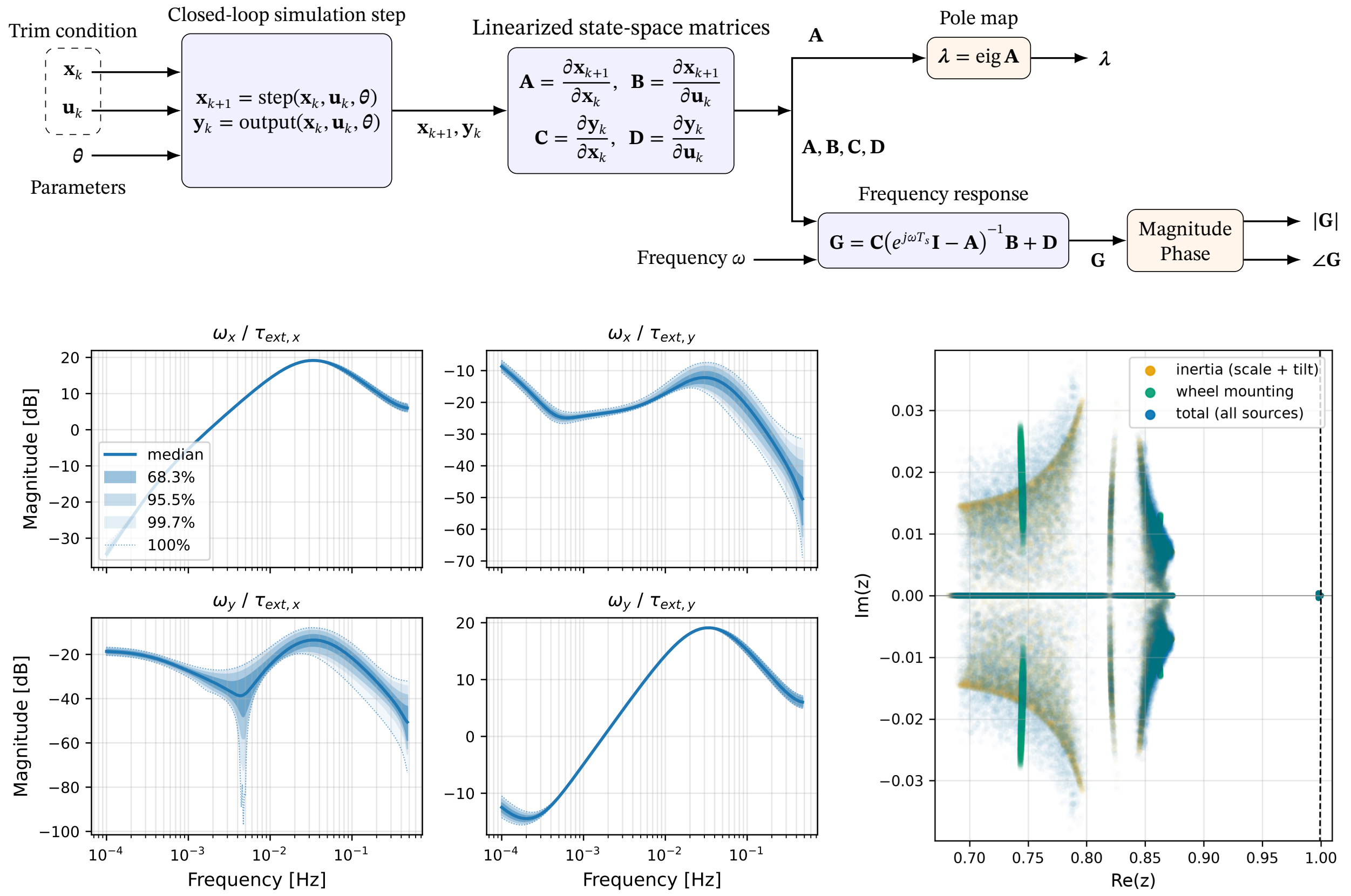
\begin{figure}[htb]
  \centering
  \begin{subfigure}[t]{\textwidth}
      \centering
        \resizebox{\textwidth}{!}{%
        \begin{tikzpicture}[
          node distance=0.85cm and 1.1cm,
          block/.style={draw, rounded corners, fill=blue!6, inner sep=5pt, align=center, font=\small},
          outblock/.style={draw, rounded corners, fill=orange!8, inner sep=5pt, align=center, font=\small},
          fixedblock/.style={draw, rounded corners, fill=gray!10, inner sep=4pt, align=center, font=\scriptsize},
          arr/.style={-{Latex[length=2.2mm]}, thick},
          lbl/.style={font=\small, align=center}
        ]
        
        \node[block, minimum height=2.4cm, label={above:{\small Closed-loop simulation step}}] (f)
              {$\mathbf x_{k+1}=\mathrm{step}(\mathbf x_k,\mathbf u_k,\boldsymbol\theta)$\\$\mathbf y_k=\mathrm{output}(\mathbf x_k,\mathbf u_k,\boldsymbol\theta)$};
        
        \node[lbl, left=1.4cm of f.west, yshift=0.6cm] (xk_lbl) {$\mathbf x_k$};
        \node[lbl, left=1.4cm of f.west] (uk_lbl) {$\mathbf u_k$};
        \node[lbl, left=1.4cm of f.west, yshift=-0.7cm] (th_lbl) {$\boldsymbol\theta$};
        
        \node[draw, dashed, rounded corners, inner sep=4pt, fit=(xk_lbl)(uk_lbl)] (trimbox) {};
        \node[lbl, above=1pt of trimbox.north] {Trim condition};
        \node[lbl, below=1pt of th_lbl] {Parameters};
        
        \draw[arr] (xk_lbl.east) -- ($(f.west)+(0,0.6cm)$);
        \draw[arr] (uk_lbl.east) -- (f.west);
        \draw[arr] (th_lbl.east) -- ($(f.west)+(0,-0.7cm)$);
        
        \node[block, right=1.8cm of f,
              label={above:{Linearized state-space matrices}}] (jac)
              {$\mathbf A = \dfrac{\partial \mathbf x_{k+1}}{\partial \mathbf x_k}, \ \ \mathbf B = \dfrac{\partial \mathbf x_{k+1}}{\partial \mathbf u_k}$\\[3pt] $\mathbf C = \dfrac{\partial \mathbf y_k}{\partial \mathbf x_k}, \ \ \mathbf D = \dfrac{\partial \mathbf y_k}{\partial \mathbf u_k}$};
        
        \draw[arr] (f) -- (jac) node[lbl, midway, below=2pt] {$\mathbf x_{k+1}, \mathbf y_k$};
        
        \node[outblock, above right=-0.5cm and 3cm of jac,
              label={above:{\small Pole map}}] (poles) {$\boldsymbol\lambda = \operatorname{eig}\mathbf A$};
        \node[block, below right=0.6cm and 1.3cm of jac,
              label={above:{\small Frequency response}}] (gcalc)
              {$\mathbf G = \mathbf C\bigl(e^{j\omega T_s}\mathbf I-\mathbf A\bigr)^{-1}\mathbf B+\mathbf D$};
        
        \node[lbl, left=1.0cm of gcalc.west, yshift=-0.3cm] (omega_lbl) {Frequency $\omega$};
        \draw[arr] (omega_lbl.east) -- ($(gcalc.west)+(0,-0.3cm)$);
        
        \node[outblock, right=0.9cm of gcalc] (magphase)
              {Magnitude\\Phase};
        
        \draw[arr] (jac.east) -- ++(0.9cm,0) coordinate (fork);
        \draw[arr] (fork) |- (poles.west) node[lbl, pos=0.5, above right=5pt] {$\mathbf A$};
        \draw[arr] (fork) |- ($(gcalc.west)+(0,0.3cm)$) node[lbl, pos=0.25, above right=1pt] {$\mathbf A,\mathbf B,\mathbf C,\mathbf D$};
        \draw[arr] (poles.east) -- ++(0.9cm,0) node[lbl, right=1pt] {$\boldsymbol\lambda$};
        \draw[arr] (gcalc.east) -- (magphase.west) node[lbl, midway, below=2pt] {$\mathbf G$};
        \draw[arr] ($(magphase.east)+(0,0.3cm)$) -- ++(0.9cm,0) node[lbl, right=1pt] {$|\mathbf G|$};
        \draw[arr] ($(magphase.east)+(0,-0.3cm)$) -- ++(0.9cm,0) node[lbl, right=1pt] {$\angle\mathbf G$};
        
        \end{tikzpicture}%
        }
        \label{fig:comp-graph}
  \end{subfigure}
  \begin{subfigure}[t]{0.615\textwidth}
    \centering
    \includegraphics[width=\textwidth]{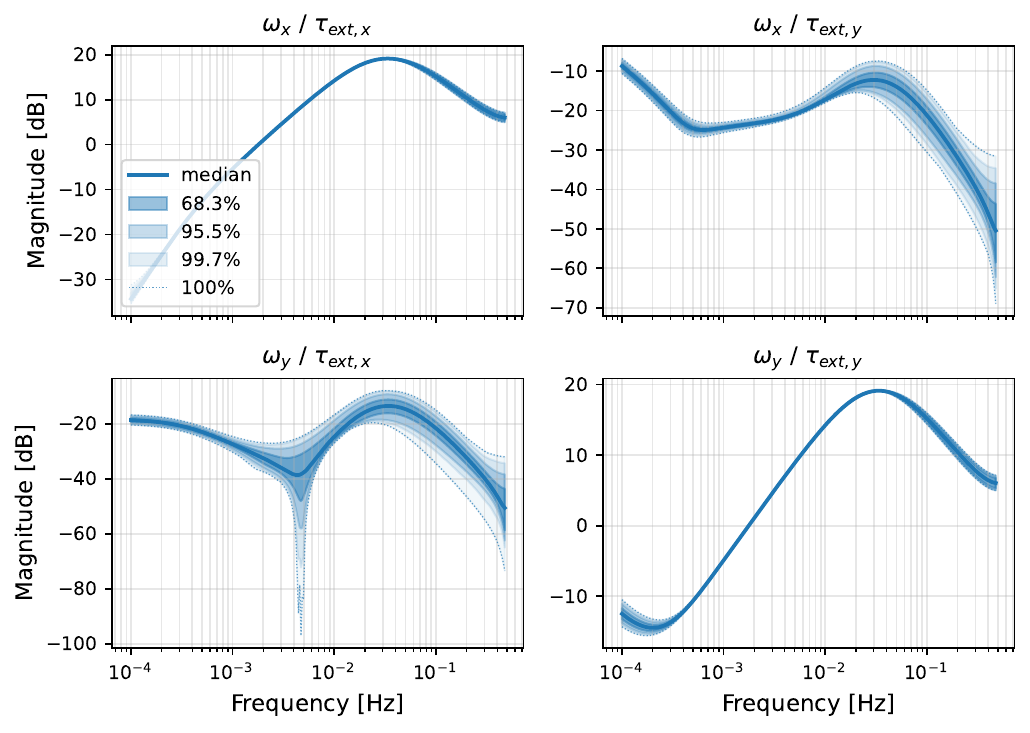}
    \label{fig:freq-domain-bode}
  \end{subfigure}
  \hfill
  \begin{subfigure}[t]{0.375\textwidth}
    \centering
    \includegraphics[width=\textwidth]{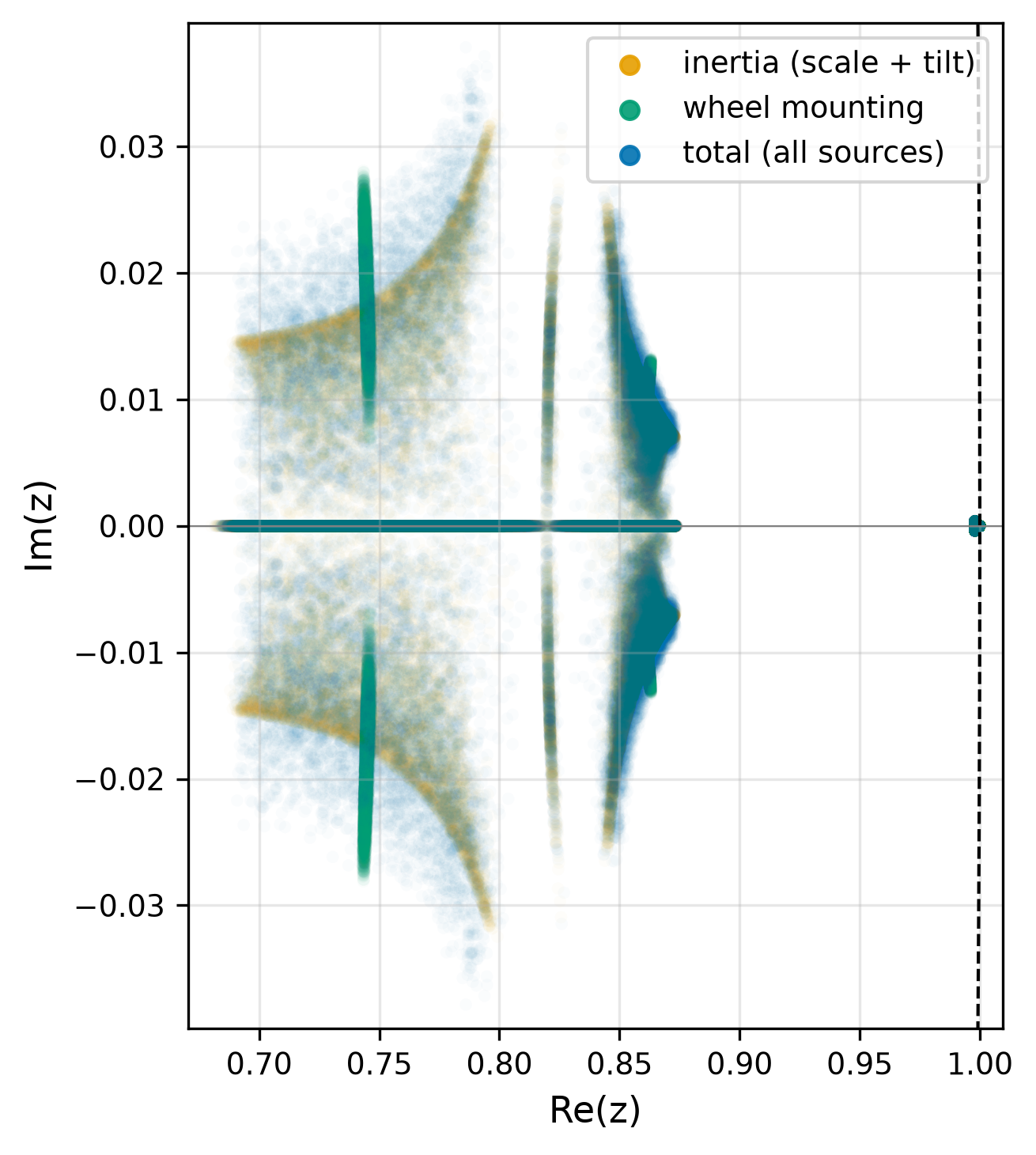}
    \label{fig:freq-domain-poles}
  \end{subfigure}
  \caption{Example of hardware accelerated frequency domain analysis using \astrograd models. 
  \textbf{Top:} Computational graph. \textbf{Bottom left:} Distribution over magnitude of closed-loop frequency response from two external disturbance torque to body angular rate, obtained by linearizing the non-linear step function in nominal mode over 10~000 random physical-parameter dispersion. \textbf{Bottom right:} Poles of the discrete-time closed-loop dynamics, colored by which dispersion source was randomized: inertia scale/tilt, reaction-wheel mounting tilt, or every source together.}
  \label{fig:freq-domain}
\end{figure}

The entire map from trim conditions $(\mathbf x_{\text{k}}, \mathbf u_{\text{k}})$, parameter values $\boldsymbol\theta$, and frequency point $\omega$ to pole locations or Bode magnitude and phase can be expressed as a single \astrograd function as shown in \cref{fig:comp-graph}. This function can then be evaluated in parallel using GPU acceleration to produce a distribution of frequency responses and pole locations. \Cref{fig:freq-domain-bode} shows this approach on the satellite example, by plotting the magnitude of the 2x2 transfer matrix from two external torque disturbances to two angular rates over random parameter draws and 300 logarithmically spaced frequency points. To perform a sensitivity analysis of the pole locations, colours were used to represent which dispersion source was randomized. \textbf{The entire computation to linearize the uncertain non-linear closed-loop system and compute 10~000 eigenvalues and frequency responses took less than 10 seconds on the GPU, demonstrating a significant improvement over heritage CPU-only methods}.

\subsection{Hardware accelerated robust controller design}

Spacecraft control design optimization problems can be formulated as minimizing the cost $f(\mathbf{x}): \mathbb{R}^D \rightarrow \mathbb{R}$ over the design parameters $\mathbf{x} \in \mathbb{R}^D$, i.e.
\begin{equation}
    \mathbf{x}^{\star} = \arg\min_{\mathbf{x}} f(\mathbf{x})\quad \text{such that}\quad \mathbf{x}_d \in \left[l_d, u_d\right],\quad\forall d = 1,\dots,D
\end{equation}
Whenever $f$ is differentiable, automatic differentiation and gradient-based
solvers apply directly. However, most of the relevant spacecraft control design problems are neither convex nor differentiable. Therefore, one has to rely on derivative-free optimization methods \cite{evosax2022github}.
Hardware accelerators make this tractable at scale by leveraging massive parallelization: the function itself can be evaluated in parallel, or many candidate parameters can be evaluated at once.
Two examples are reported and they use the same CubeSat scenario and control algorithm as in \cref{section:case_studies:satellite}. The time $T_{acq}$ to complete the acquisition sequence is the key performance metric was chosen for the subsequent tuning since it drives sizing of power and energy storage components.

\subsubsection{Robust controller design using performance distribution shaping}

Stochastic robust optimization of the controller parameters $\mathbf{x} = [k_{\mathrm{bdot}},\, k_{\mathrm{slew}},\, k_{\mathrm{rate}}]$ introduced in \cref{subsec:simulator overview}, is performed with the goal of minimizing average acquisition time, while enforcing requirement satisfaction.
\begin{equation}
  f(\mathbf x)\;=\;
  Q_{0.5}(\mathbf x)
  +\sum_{i} w_{i} \max\left[0, Q_{i}(\mathbf x)-Q_{i,\mathrm{req}}\right]^{2} \qquad\text{with}\qquad i \in \{0.5,\, 0.8413,\, 0.9772,\, 0.9987\}
  \label{eq:pdf-los}
\end{equation}
$Q_i$ is the quantile over the desired acquisition time metric $T_{acq}$, estimated from a batch of simulations at design $\mathbf{x}$. The first term of \cref{eq:pdf-los} is the mean performance, while the second term penalizes violation of the confidence levels, weighted by $w_i$. Once a design is compliant, the penalty vanishes, so the search keeps improving performance instead of stopping at the first admissible point.
The search uses CMA-ES (Covariance Matrix Adaptation Evolution Strategy), a derivative-free, black-box optimizer for continuous parameter vectors. 
Requirements are set tighter than what the default gains achieve, so the baseline violates them and the optimizer has to find a solution that respects them.
Given the dimension of the search space, a population of 10 individuals over 3 generations is enough: the entire search takes \textbf{less than 1 minute} on GPU-accelerated hardware.

\begin{figure}[htbp]
  \centering
  \begin{subfigure}[b]{0.48\textwidth}
    \centering
    \includegraphics[width=\textwidth]{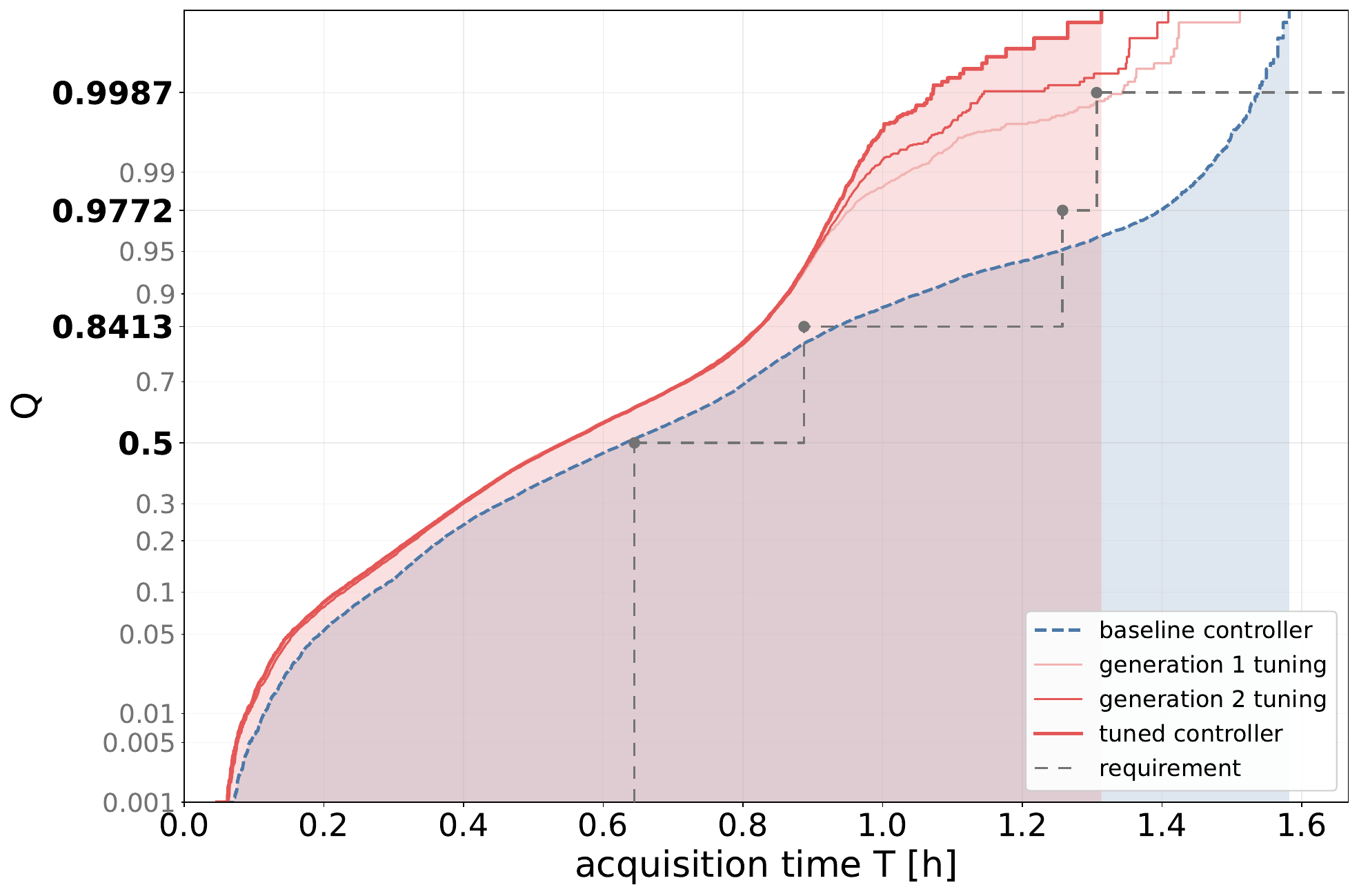}
    \caption{}
    \label{fig:pdf-shaping-cdf}
  \end{subfigure}
  \hfill
  \begin{subfigure}[b]{0.48\textwidth}
    \centering
    \includegraphics[width=\textwidth]{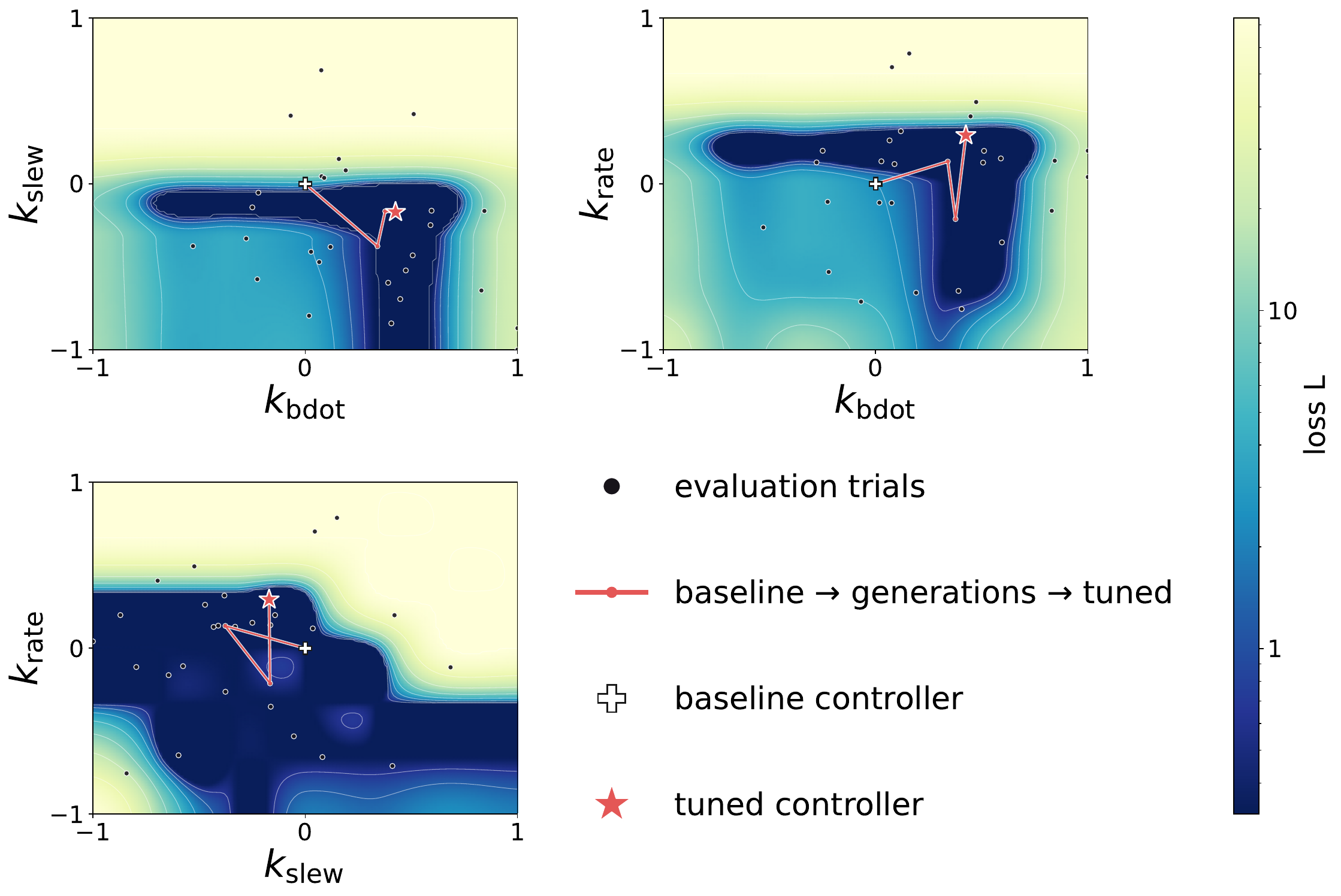}
    \caption{}
    \label{fig:pdf-shaping-landscape}
  \end{subfigure}
  \caption{PDF shaping with \astrograd. \textbf{(a)} Evolution of the cumulative density function, evaluated on 10000 random draws, moving towards the left during the optimization, from the first generation to the final tuned gains. \textbf{(b)} Landscape of the loss function for the evolutionary search of control gains.}
  \label{fig:pdf-shaping}
\end{figure}
\Cref{fig:pdf-shaping-cdf} shows the outcome: while the baseline gains violate some of the quantile requirements, the tuned gains leads to full compliance with margins. \Cref{fig:pdf-shaping-landscape} shows the gains evolving generation by generation on the loss landscape, converging to the basin. Because the loss is built directly from Monte Carlo quantiles, requirement satisfaction is embedded in the optimization itself, which is what makes the result robust.

The same tuning approach can generalize to system-level design by including additional system-level variables such as actuator sizing or mass and inertia allocation in the vector of tuneable parameters $\mathbf{x}$.

\subsubsection{Worst-case parameter search}
By simply changing the cost function, we can also perform a deterministic worst-case analysis of the closed-loop system for a fixed set of controller parameters. For example, to determine the worst-case acquisition time $T_{acq}(\mathbf{p})$ over the set of simulation parameters $\mathbf{p} \in \mathcal{P}$, including the initial attitude and angular velocity, drag coefficient $C_d$, and inertia components, we solve the following optimization problem using the same global optimization method, CMA-ES:
\begin{equation}
    \mathbf{p}^{\star} \;=\; \arg\max_{\mathbf{p} \in \mathcal{P}} \; T_{acq}(\mathbf{p}),
    \label{eq:adversarial}
\end{equation}
To ensure that the simulation is deterministic in this case, all random noise signals are set to zero.

\begin{figure}[htbp]
  \centering
  \begin{subfigure}[b]{0.48\textwidth}
    \centering
    \includegraphics[width=\textwidth]{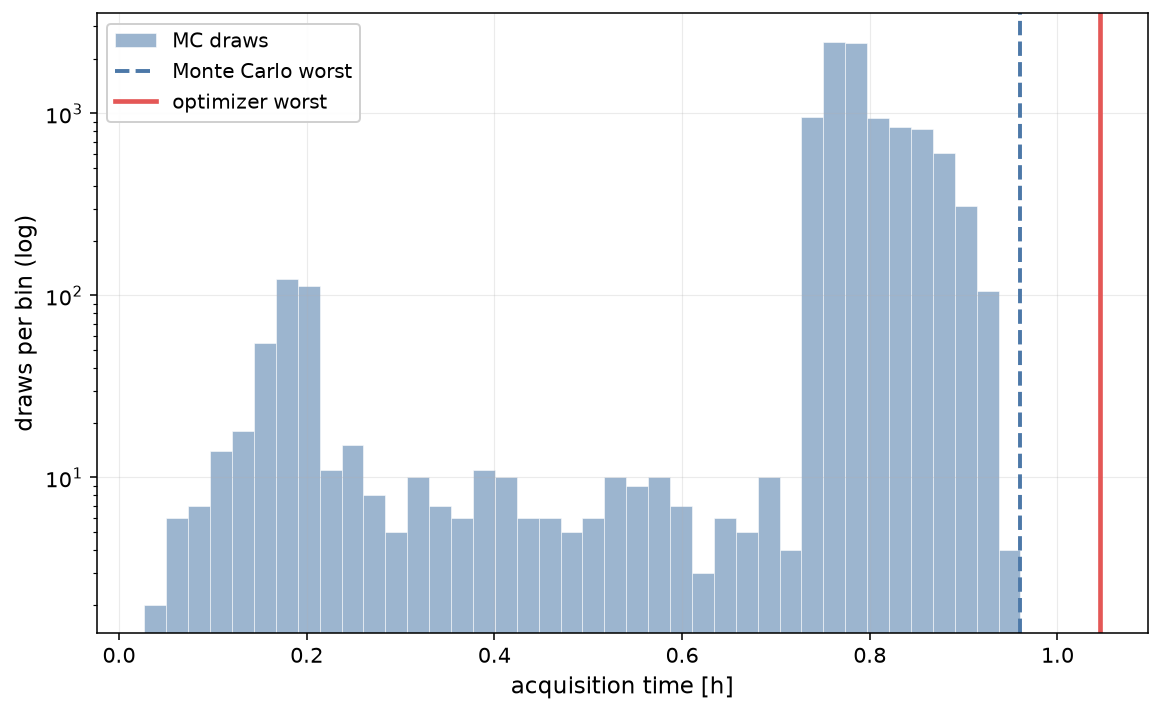}
    \caption{}
    \label{fig:adversarial_distribution}
  \end{subfigure}
  \hfill
  \begin{subfigure}[b]{0.48\textwidth}
    \centering
    \includegraphics[width=\textwidth]{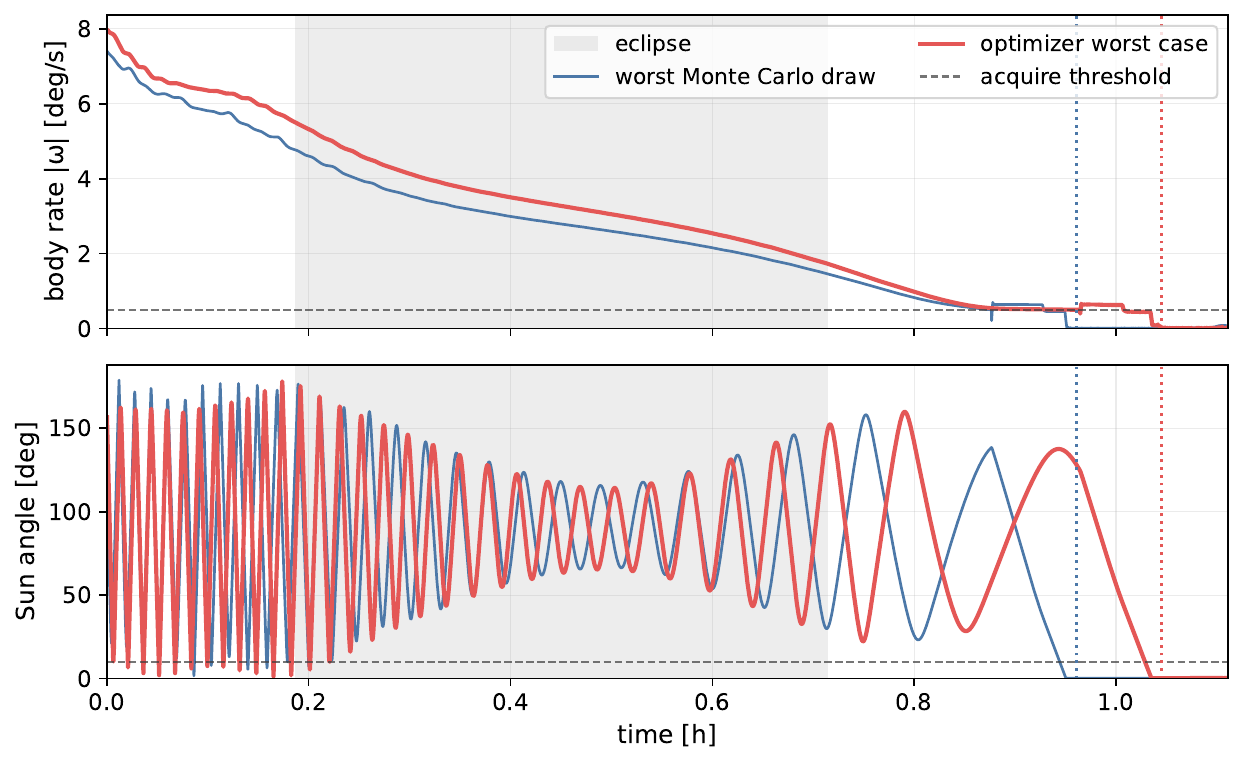}
    \caption{}
    \label{fig:adversarial_trajectory}
  \end{subfigure}
  \caption{Optimization-based worst-case search versus standard random sampling. The global optimizer rapidly converges to a problematic parameter combination that was not encountered even after 10 000 simulations.}
  \label{fig:adversarial}
\end{figure}

\Cref{fig:adversarial} validates the result against a Monte Carlo campaign drawing from the same envelope $\mathcal{P}$. The adversarial parameters yield an acquisition time beyond the campaign's own $99.87\%$ quantile: random sampling estimates the bulk of $p(T)$, whereas a directed search over $\mathcal{P}$ efficiently locates its support boundary, doing so in only 1920 rollouts ($64$ individuals over $30$ generations). 
This is of particular importance, since it allows to discover extreme conditions that may not be found by just sampling the variables space.
Here the worst case found is a time consuming detumbling (\cref{fig:adversarial_trajectory}). 
The analysis also reveals a bimodal distribution across the Monte Carlo samples. Because Sun-pointing relies on Sun sensor measurements, the manoeuvre either completes before eclipse entry or must wait until the spacecraft exits eclipse.

\subsection{Hardware accelerated Local Entry Corridor analysis for a Mars lander}
\label{section:case_studies:entry_corridor_analysis}

We perform a local entry corridor analysis for an atmospheric entry, descent and landing (EDL) scenario on Mars with the Phoenix capsule, which is typically used to determine the best entry conditions. This demonstrates \astrograd's capability to perform not only one but \textit{multiple} large-scale Monte Carlo campaigns and advanced statistical analysis in a single execution, while including realistic lookup table-based atmospheric and aerodynamic models.

The capsule's equations of motion are expressed in a Mars-centered-rotating frame \cite{Lee2024AMissions}. A first parachute is deployed when the capsule's air speed crosses Mach 2, and a second parachute 20 seconds later. Several masses, including parachutes and heat shield, are jettisoned sequentially throughout the descent, dropping the capsule's mass from 2100 kg at the beginning of the atmospheric entry to approximately 1300 kg at an altitude of 1 km above the ground, moment which is supposed to initiate a powered descent phase and is currently not simulated in this scenario. The parachute's drag coefficients employ a custom simplified table without any specific drag inflation profile before the power descent phase.  The capsule's aerodynamic drag coefficient tables are loaded from the Phoenix Aerodynamics Database \cite{Edquist2011AerodynamicsCapsule} assuming a constant bank angle of 0°, while the parachute's coefficients employ a custom table.

\subsubsection{Monte Carlo simulation}
\begin{figure}[h]
    \centering
    \includegraphics[width=\textwidth]{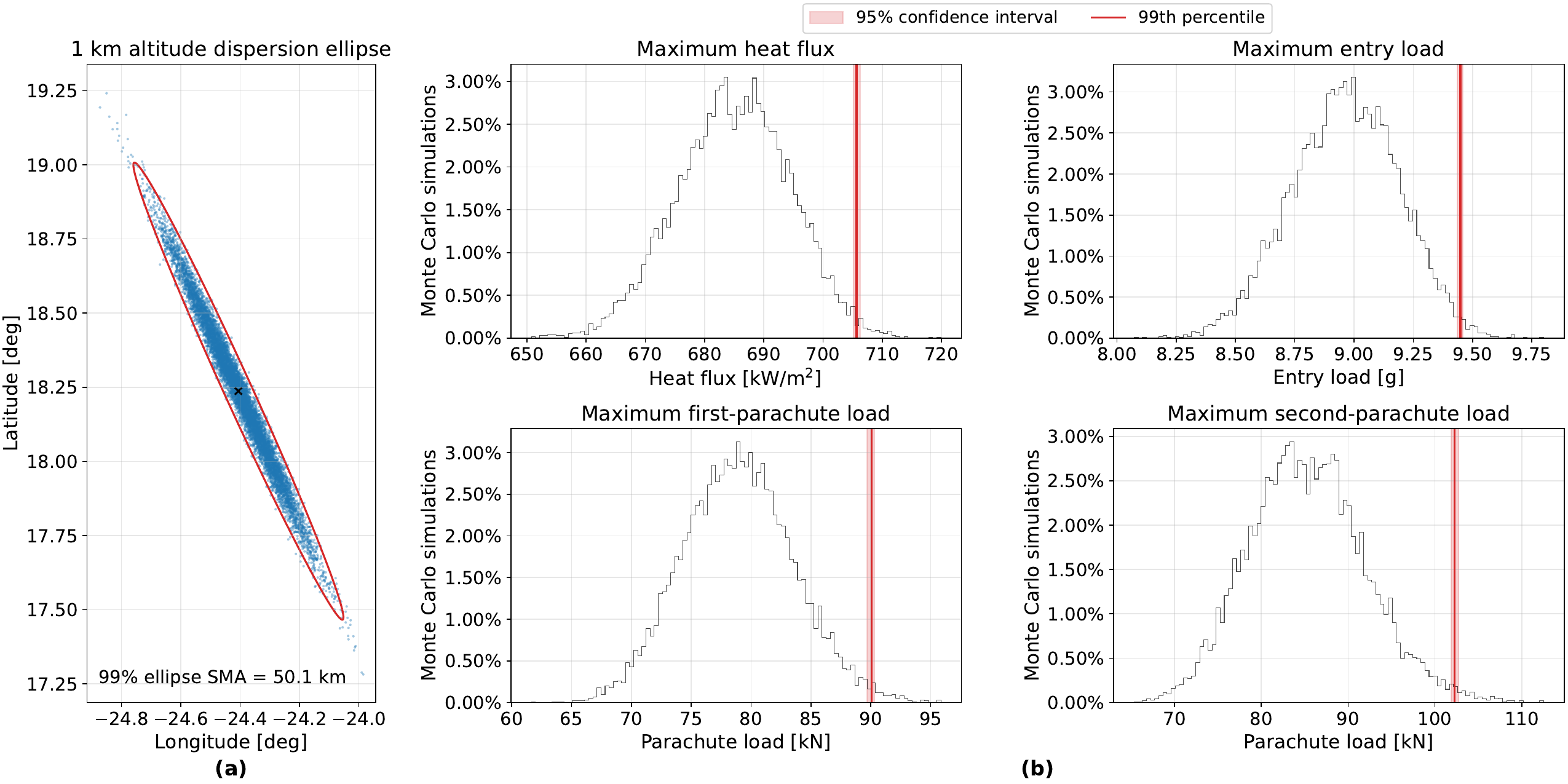}
    \caption{
        Statistical analysis of 10 000 Monte Carlo simulations of a Mars EDL scenario with nominal flight-path angle of -12°. \textbf{(a)} Position dispersion at 1 km altitude of all simulated trajectories with a fitted 99\% coverage ellipse. \textbf{(b)} Distributions of the maximum reached thermal and mechanical loads across all simulations. The vertical red line locates the 99th-percentile value, while the shaded regions display the 95\% confidence interval on the location of this percentile.
    }
    \label{fig:corridor_stats}
\end{figure}

We generate 10 000 entry conditions at the so-called Entry Interface Point (EIP) defined at a radial distance of 3516 km, with a randomly dispersed initial flight-path angle (FPA), along-track and cross track positions around a nominal FPA of -12° and a nominal co-rotating entry velocity of 6373 m/s. Each simulation randomly offsets the parachutes' drag coefficients by $\pm$15\%. The capsule's drag coefficient is dispersed by $\pm$5\% until Mach 6.3 before increasing linearly to $\pm$10\% from Mach 6.3 to 4.1. Mars Climate Database 6.1 \cite{millour2022mars} has been used to generate 3000 profiles of density and speed of sound as function of altitude. One of these 3000 profiles is randomly chosen for each simulation. The 10 000 initial conditions are propagated with an RK4 integrator with a time step of 0.1 s until the capsule reaches an altitude of 1 km.
During each simulated trajectory, we keep track of the maximum reached mechanical and thermal loads, namely: capsule g-load during entry phase, parachute drag loads, heat flux, which is computed from the Sutton-Graves equation, and heat load.
\Cref{fig:corridor_stats} (a) displays the 99\%-coverage ellipse fitted on the 10 000 dispersed final positions at 1 km, while (b) shows the distribution of the maximum value reached by each load across all simulations. The red vertical line marks the 99th percentile value. Because this percentile is estimated from a finite number of Monte Carlo samples, its exact value is uncertain. Thus the shaded regions in red delimit the 95\% confidence interval on the location of this percentile, which were estimated using statistical bootstrapping with 1 000 re-samplings.

\subsubsection{Local Entry Corridor analysis}

\begin{figure}[htb]
    \centering
    \begin{minipage}[t]{0.45\textwidth}
        \vspace{0pt}
        \caption{
            Local Entry Corridor analysis useful to choose the best flight path angle for a Mars EDL scenario.
            For each of the nine nominal flight-path angles, 100 000 Monte Carlo simulations
            were performed with dispersed initial conditions, aerodynamic coefficients and atmospheric tables. Thermal and mechanical-load curves show the estimated
            99th-percentile of the maximum reached value across all 100 000 simulations (similarly to \cref{fig:corridor_stats}).
            The dispersion semi-major axis corresponds to the 99\%-coverage ellipse of the final positions at an altitude of 1 km. All quantities are
            normalized by their allowable limits indicated in the legend.
            The execution time for all 900 000 simulations was 2 minutes on a consumer Nvidia RTX 3070 GPU.
        }
        \label{fig:corridor_analysis}
    \end{minipage}
    \hfill
    \begin{minipage}[t]{0.5\textwidth}
        \vspace{0pt}
        \centering
        \includegraphics[width=\linewidth]{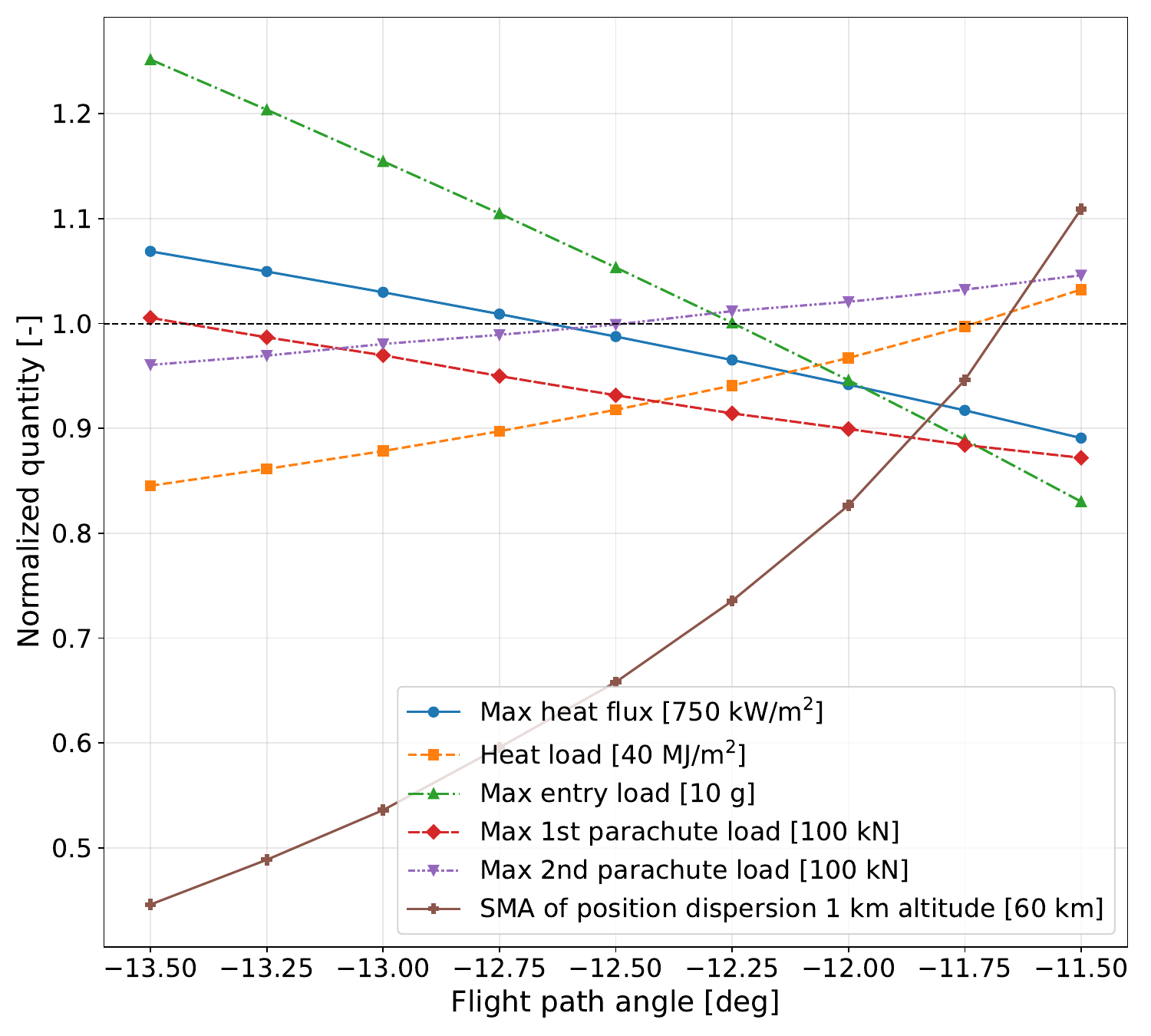}
    \end{minipage}
\end{figure}

We now scale and repeat the previous Monte Carlo campaign for 9 different nominal entry FPAs ranging from -13.5° to -11.5°. For each FPA, 100 000 initial conditions are generated with the same dispersion rules as the previous run.
\textbf{All 900 000 simulations are dispatched at once in parallel on GPU for a total execution time of 2 minutes}.
We repeat  the same statistical analysis on the maximum reached thermal and mechanical loads for each of the 9 Monte Carlo campaigns, and plot the resulting constraint utilizations in \cref{fig:corridor_analysis}.

\subsection{Uncertainty propagation using differentiable simulation}
\label{section:case_studies:uncertainty_propagation}

We reuse the same capsule model implemented for the large-scale Monte Carlo-based corridor analysis in section \ref{section:case_studies:entry_corridor_analysis} to validate uncertainty propagation of the capsule's state during entry using linear covariance propagation. We use this case study to demonstrate how to exploit the automatic differentiation capabilities of \textit{astrograd} to compute analytical Jacobians of complex physical models in a practical scenario.

The physical state of the capsule is given by:
\begin{equation}
    \mathbf{x} = [r, \theta, \phi, V, \gamma, \psi] \in\mathbb{R}^6
\end{equation}
where \(r\) is the capsule's geocentric radius, \(\theta\) is longitude, \(\phi\) is latitude, \(V\) is atmosphere-relative speed, \(\gamma\) is the flight-path angle, and \(\psi\) is the azimuth angle. We augment the physical state \(\mathbf{x}\) into \(\mathbf{z} = [\mathbf{x}, \mathbf{p}]\).
Here \(\mathbf{p} = [p_D, p_\rho, p_\mathrm{sos}] \in \mathbb{R}^3\) are trajectory parameters that quantify respectively the deviation on the capsule's nominal drag coefficient, nominal atmospheric density, and speed of sound profiles.
The discrete-time dynamics of the augmented state \(\mathbf{z}_k = [\mathbf{x}_k,\mathbf{p}_k]\) is then:
\begin{equation}
    \begin{bmatrix}
        \mathbf{x}_{k+1}\\
        \mathbf{p}_{k+1}\\
    \end{bmatrix}
    =
    \underbrace{\begin{bmatrix}
        \mathrm{step}(\mathbf{x}_k, \mathbf{p}_k, \mathbf{w}_k)\\
        \mathbf{p}_k\\
    \end{bmatrix}}_{\mathbf{F}(\mathbf{z}_k, \mathbf{w}_k)},
    \quad
    \mathbf{w}_k \sim \mathcal{N}(0, \mathbf{I})
\end{equation}
with the step function being an RK4 step over the capsule's dynamics. A random process noise \(\mathbf{w}_k\) is injected at each time step.

The uncertainty on the augmented state is modelled by a running mean \(\mathbf{z}_k\) and covariance \(\mathbf{P}_k\). Assuming the system behaves linearly during entry, the system's uncertainty is propagated from one time step to the next one as:
\begin{equation}\label{eqn:lincov}
    \begin{cases}
      \mathbf{z}_{k+1} = \mathbf{F}(\mathbf{z}_k, \mathbf{0})\\
      \mathbf{P}_{k+1} = \mathbf{A}_k \mathbf{P}_{k} \mathbf{A}_k^\top + \mathbf{L}_k\mathbf{L}_k^\top
    \end{cases},
    \quad
     \mathbf{A}_k = \left.\frac{\partial \mathbf{F}(\mathbf{z}, \mathbf{w})}{\partial \mathbf{z}}\right|_{\mathbf{z}=\mathbf{z}_k,\mathbf{w}=\mathbf{0}},
    \quad
     \mathbf{L}_k = \left.\frac{\partial \mathbf{F}(\mathbf{z}, \mathbf{w})}{\partial \mathbf{w}}\right|_{\mathbf{z}=\mathbf{z}_k,\mathbf{w}=\mathbf{0}}
\end{equation}
The Jacobians \(\mathbf{A}_k\) and \(\mathbf{L}_k\) at each time step are computed analytically using \textit{astrograd}'s automatic differentiation directly on our already implemented augmented step function \(\mathbf{F}\), which includes the full non-linear capsule dynamics with interpolated look-ups of atmospheric profiles and nominal drag coefficients.

\begin{figure}[htb]
    \centering
    \includegraphics[width=.9\textwidth]{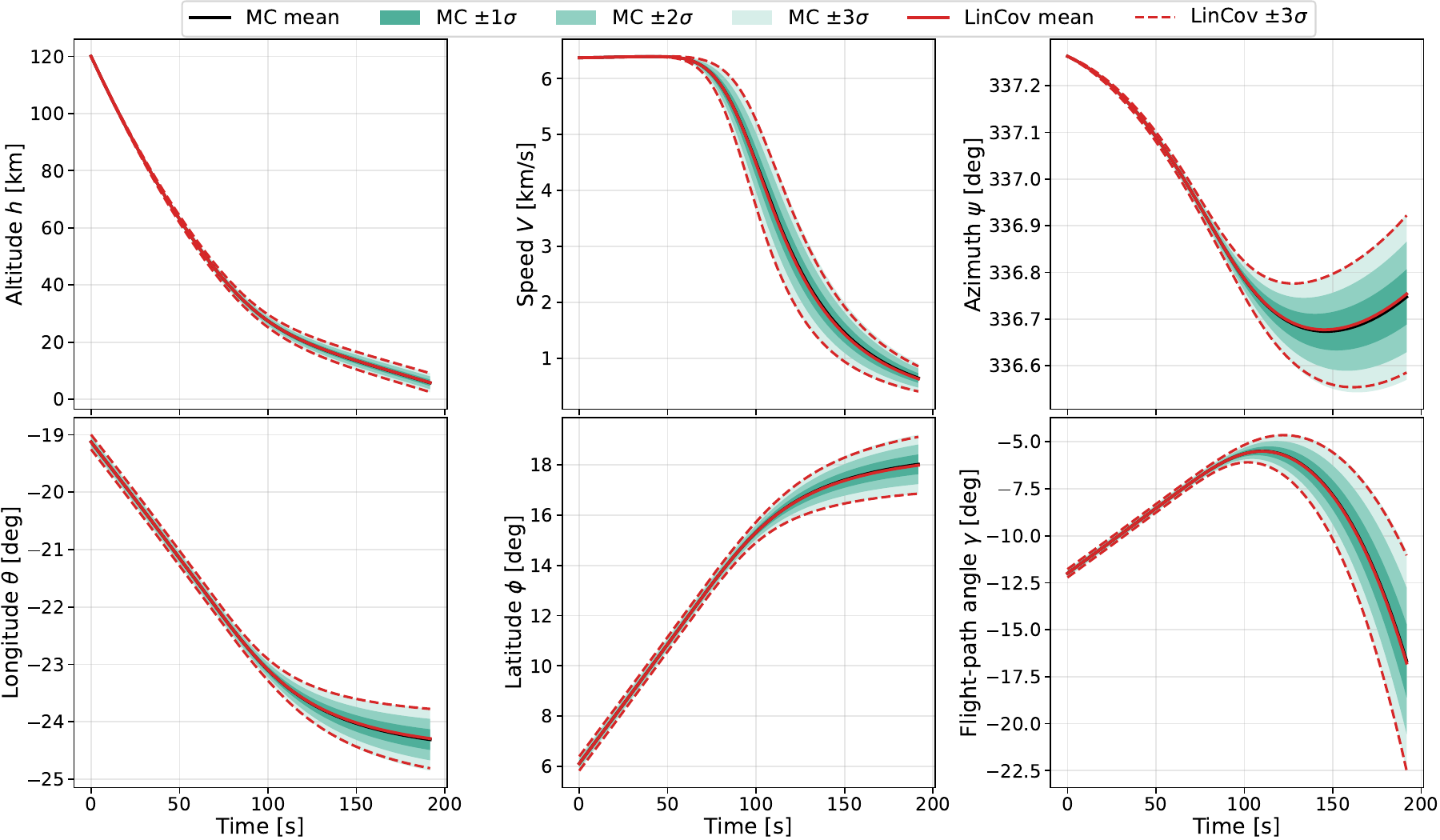}
    \caption{
        Uncertainty propagation with linear covariance on a Mars entry phase. The shaded green regions display the 1-, 2- and 3-sigma uncertainty bounds estimated from 10~000 Monte Carlo simulations with dispersed initial conditions, parameters and process noise. Red dashed lines show the predicted 3-sigma uncertainty using linear covariance propagation.
    }
    \label{fig:uncertain_prop}
\end{figure}

We evaluate linear covariance propagation (LinCov) against 10~000 Monte Carlo simulations with random initial conditions and parameters dispersed similarly as in section \ref{section:case_studies:entry_corridor_analysis}. The trajectory parameters are randomly sampled from a standard unit Gaussian distribution. All simulations use the same atmosphere profile. The initial mean augmented state \(\mathbf{z}_0\) and covariance \({\mathbf{P}}_0\) are estimated from these 10 000 initial conditions and propagated according to \cref{eqn:lincov}. A comparison between the uncertainty on the trajectory of different state variables predicted by LinCov against the estimated uncertainties from the Monte Carlo runs is shown in \cref{fig:uncertain_prop} and demonstrate that LinCov can effectively capture the evolution of the system's uncertainty during entry phase.

\subsection{Gradient-based trajectory optimization using differentiable simulators}

\label{section:case_studies:trajectory_optimization}
This case study shows the CasADi side of \astrograd's shared model in practice: the same state-propagation step function used elsewhere for simulation and analysis with JAX is here expressed symbolically, for use as the dynamics, cost, and constraints of a trajectory optimization problem, whether solved offline or online. The resulting model compiles to library-free C code through CasADi's code generation utilities, ready for deployment on flight processors.
We demonstrate a 1U CubeSat completing a series of underactuated slews using only magnetorquers. The goal is to maximize the total observation time during a flyover in which several points of interest (POIs) are kept within a camera's field of view (FOV) subject to the magnetorquer's maximum torque and an angular rate limit needed for clear imagery. We set up the non-convex optimization problem with CasADi's \textit{Opti} framework and solve it with the IPOPT solver. 

For the optimization we consider, at each timestep $k$, a state $\mathbf{x}_k = [\mathbf{q}_k,\boldsymbol{\omega}_k] \in \mathbb{R}^7$ consisting of the spacecraft's scalar-first body-to-inertial quaternion and body angular rate. We formulate the optimization problem as follows:
\begin{equation}
    \begin{aligned}
        \underset{\mathbf{x} \in \mathbb{R}^{N \times 7},\, \mathbf{u} \in \mathbb{R}^{N \times 3},\, \mathbf{s} \in \mathbb{R}^{N \times M}}{\text{minimize}} \quad
            & \sum_{k=0}^{N-1} {\mathbf{w}_k^\top \mathbf{s}_{k} + \lambda\lVert \mathbf{u}_k \rVert_2^2} && \text{subject to} \quad \\
            & \mathbf{x}_0 = \mathbf{x}_{\text{init}}           && \text{(initial state)} \\
            & 0 \preceq \mathbf{s}           && \text{(slack variable non-negativity constraint)} \\
            & -W_{max} \preceq \boldsymbol{\omega} \preceq W_{max}              && \text{(angular rate constraint)} \\
            & -U_{max} \preceq \mathbf{u} \preceq U_{max}          && \text{(magnetorquer input constraint)} \\
            & \text{for} \quad k \in \{0,\dots,N-1\}:\\
            & \quad\mathbf{x}_{k+1} = \text{step}(\mathbf{x}_k, \mathbf{u}_k) && \text{(rotational state propagator built using \astrograd)} \\
            & \quad\text{for} \quad i \in \{1,\dots,M\}: \\
            & \quad\quad\mathbf{p}_{k, i}^\top \mathbf{R}(\mathbf{q}_k)\mathbf{b} \leq \Theta_{max} +  \mathbf{s}_{k, i} && \text{(FOV pointing constraint)} \\
    \end{aligned}
\end{equation}
where the slack variables $\mathbf{s}$ are used to penalize FOV pointing constraint violations beyond the $\Theta_{max}$ cosine half-angle. The weighted $\mathbf{w}_k$ is used to normalize the cost of these violations. The norm of the magnetorquer commands $\mathbf{u}_k$ is penalized in the cost function through the $\lambda$ weight. $\mathbf{R}(\mathbf{q}_k)$ is the rotation matrix for quaternion $\mathbf{q}_k$, $\mathbf{b}$ the boresight vector to align with each POI, $\mathbf{p}_{k,i}$ the unit line-of-sight to the $i$-th of $M$ POIs, $U_{max}=0.20$ A$\cdot$m$^2$ the per-axis magnetorquer limit, and $W_{max}=0.8\,^\circ/\mathrm{s}$ the angular rate limit needed for clear imagery. $\preceq$ applies element-wise. The problem is solved iteratively, reweighting $\mathbf{w}_k = 1/\left(\overline{\mathbf{s}}_k + \epsilon\right)$ from the previous iteration's slack solution $\overline{\mathbf{s}}_k$ ($\epsilon$ avoiding division by zero). Rotational dynamics follow \cref{eq:rot_dynamics} but only consider the magnetorquers as actuators and all parameters are set to their nominal values.

\begin{figure}[htbp]
    \centering
    \includegraphics[width=\linewidth]{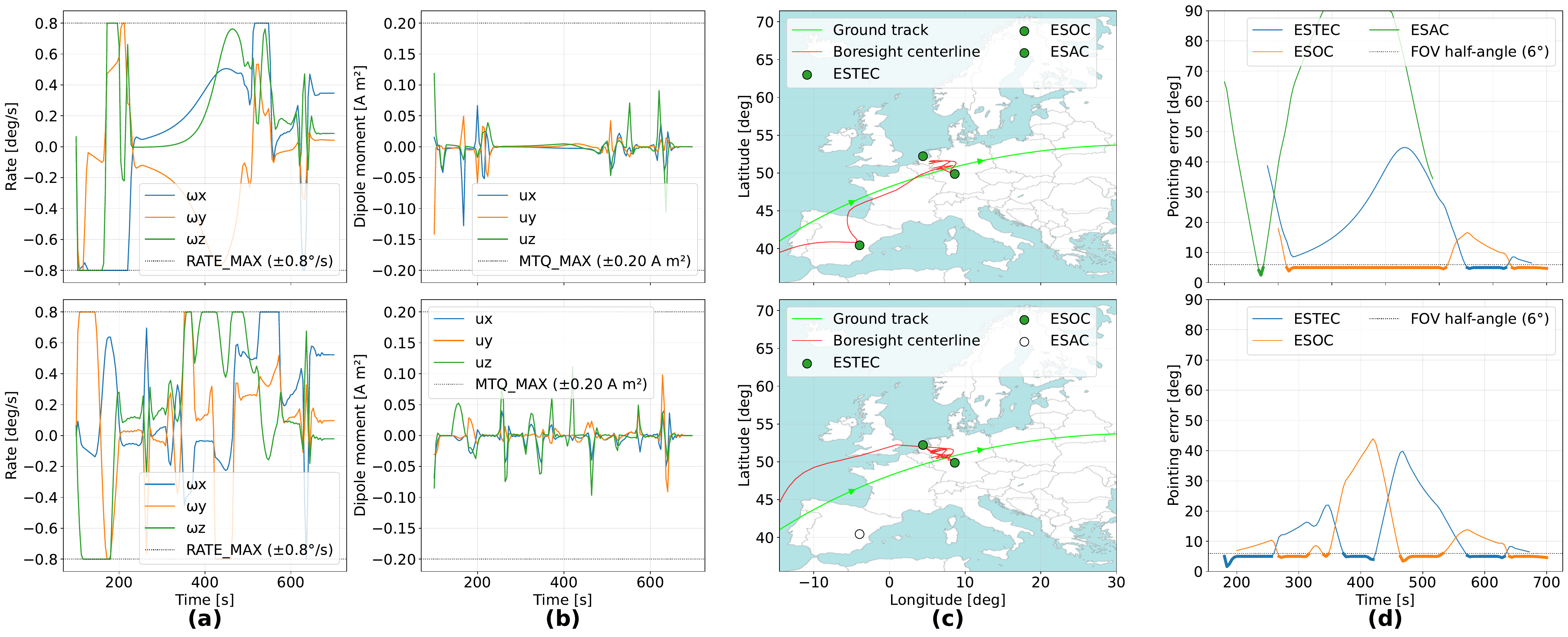} 
    \caption{Example of trajectory optimization using \astrograd propagators for observation time maximization. \textbf{(a)} Angular rates by axis. \textbf{(b)} Commanded torques by axis. \textbf{(c)} Ground-track projection. POI markers are green if observed, red if not, white if unweighted. Boresight centerline in red. \textbf{(d)} Pointing error per POI, in degrees. The dotted line marks the FOV threshold, below which the error trace is bold.}
    \label{fig:traj_overview}
\end{figure}

\Cref{fig:traj_overview} shows the result of the optimization problem using a short flyover of Europe, with several ESA sites as points of interest. Magnetorquer usage is most significant early on to leave the initial configuration and orient toward the POIs. Torque usage then drops, with brief spikes only when the boresight retargets. Panel \textbf{(d)} shows the spacecraft turns just enough to bring each POI into the FOV, without driving the pointing error further to zero once inside it. Near the end of the pass, it settles into an orientation that needs no further correction, holding the remaining POIs in view until they leave visibility. The two ground-track plots also show the solution is non-trivial: adding one POI changes the tracking solution entirely, something a classical feedback controller could not reproduce, since it lacks the capacity to plan ahead.
\section{Conclusion and future work}
This paper presented \astrograd, a spacecraft GNC library built around a single differentiable state-propagation step function that runs unmodified across machine learning and optimal control frameworks. It is shipped with a reusable graded-fidelity module library which lets the same model support GPU-accelerated Monte Carlo verification, automatic-differentiation, and C code generation for flight deployment, closing a gap no existing aerospace, optimal-control, or robotics simulation tool currently covers on its own. These capabilities were demonstrated on six representative GNC problems, from Mars entry corridor analysis to closed-loop attitude control design with flight code generation.
Several extensions are planned. The module library currently covers orbital, attitude, and environment models, the natural next steps are thermal and optical analysis and structural or flexible-body dynamics.

\astrograd is released under the ESA Software Community Licence. As an open framework built for a community that already relies on shared, validated tools, we intend \astrograd to grow the same way: contributions of new environment models, additional fidelity levels, or new backends are welcome, and we hope the reusable module library in particular becomes a common building block for differentiable astrodynamics research beyond the examples presented here.

\section*{Author contribution statement}
\textbf{Valentin Preda:} Conceptualization, Methodology, Software (backend development, environmental models, math utilities and satellite example), Investigation, Supervision, Writing.
\textbf{Nazar Misyats:} Software (backend development and EDL use cases), Validation, Investigation, Writing.
\textbf{Frederik Markus:} Software (trajectory optimization use case), Validation, Investigation, Writing.
\textbf{Lorenzo Capra:} Software (autotuning using global optimization), Validation, Investigation, Writing.

\bibliographystyle{ieeetr}
\bibliography{references, non_mendeley_references}

@misc{godot_esa,
  author = {ESA/ESOC},
  title = {GODOT: General Orbit Determination and Optimization Toolkit},
  howpublished = {\url{https://godot.io.esa.int/}},
  note = {Accessed: 2026-08-31}
}

@article{andersson2019casadi,
  title={CasADi: a software framework for nonlinear optimization and optimal control},
  author={Andersson, Joel AE and Gillis, Joris and Horn, Greg and Rawlings, James B and Diehl, Moritz},
  journal={Mathematical Programming Computation},
  volume={11},
  number={1},
  pages={1--36},
  year={2019},
  publisher={Springer}
}

@inproceedings{maisonobe2010orekit,
  title={Orekit: An open source library for operational flight dynamics applications},
  author={Maisonobe, Luc and Pommier, V{\'e}ronique and Parraud, Pascal},
  booktitle={Proceedings of the 4th International Conference on Astrodynamics Tools and Techniques},
  pages={3--6},
  year={2010},
}

@inproceedings{abadi2016tensorflow,
  title={TensorFlow: a system for Large-Scale machine learning},
  author={Abadi, Mart{\'\i}n and Barham, Paul and Chen, Jianmin and Chen, Zhifeng and Davis, Andy and Dean, Jeffrey and Devin, Matthieu and Ghemawat, Sanjay and Irving, Geoffrey and Isard, Michael and others},
  booktitle={12th USENIX symposium on operating systems design and implementation (OSDI 16)},
  pages={265--283},
  year={2016}
}

@article{evosax2022github,
    author  = {Robert Tjarko Lange},
    title   = {evosax: JAX-based Evolution Strategies},
    journal = {arXiv preprint arXiv:2212.04180},
    year    = {2022},
}

@inproceedings{cremaschi2018astos,
  title={ASTOS, a reconfigurable software for design of mega constellations, operation of Flying Laptop and end-of-life disposal},
  author={Cremaschi, Francesco and Weikert, Sven and Sch{\"a}ff, Sven and Wiegand, Andreas},
  booktitle={2018 SpaceOps Conference},
  pages={2496},
  year={2018}
}

@article{kenneally2020basilisk,
  title={Basilisk: A flexible, scalable and modular astrodynamics simulation framework},
  author={Kenneally, Patrick W and Piggott, Scott and Schaub, Hanspeter},
  journal={Journal of aerospace information systems},
  volume={17},
  number={9},
  pages={496--507},
  year={2020},
  publisher={American Institute of Aeronautics and Astronautics}
}

@inproceedings{conway2010general,
  title={The general mission analysis tool (GMAT): Current features and adding custom functionality},
  author={Conway, Darrel J and Hughes, Steven P},
  booktitle={International Conference on Astrodynamics Tools and Techniques (ICATT)},
  number={LEGNEW-OLDGSFC-GSFC-LN-1107},
  year={2010}
}

@article{jeon2024cusadi,
  title={Cusadi: A gpu parallelization framework for symbolic expressions and optimal control},
  author={Jeon, Se Hwan and Hong, Seungwoo and Lee, Ho Jae and Khazoom, Charles and Kim, Sangbae},
  journal={IEEE Robotics and Automation Letters},
  volume={10},
  number={2},
  pages={899--906},
  year={2024},
  publisher={IEEE}
}

@misc{jaxadi2024,
  title = {JaxADi: Bridging CasADi and JAX for Efficient Numerical Computing},
  author = {Alentev, Igor and Kozlov, Lev and Nedelchev, Simeon},
  year = {2024},
  howpublished = {https://github.com/based-robotics/jaxadi},
  note = {Accessed:  2026-08-31}
}

@inproceedings{todorov2012mujoco,
  title={Mujoco: A physics engine for model-based control},
  author={Todorov, Emanuel and Erez, Tom and Tassa, Yuval},
  booktitle={2012 IEEE/RSJ international conference on intelligent robots and systems},
  pages={5026--5033},
  year={2012},
  organization={IEEE}
}

@article{mittal2025isaac,
  title={Isaac lab: A gpu-accelerated simulation framework for multi-modal robot learning},
  author={Mittal, Mayank and Roth, Pascal and Tigue, James and Richard, Antoine and Zhang, Octi and Du, Peter and Serrano-Munoz, Antonio and Yao, Xinjie and Zurbr{\"u}gg, Ren{\'e} and Rudin, Nikita and others},
  journal={arXiv preprint arXiv:2511.04831},
  year={2025}
}

@article{freeman2021brax,
  title={Brax -- A Differentiable Physics Engine for Large Scale Rigid Body Simulation},
  author={Freeman, C. Daniel and Frey, Erik and Raichuk, Anton and Girgin, Sertan and Mordatch, Igor and Bachem, Olivier},
  journal={arXiv preprint arXiv:2106.13281},
  year={2021}
}

@article{acciarini2025dsgp4,
  title={Closing the gap between SGP4 and high-precision propagation via differentiable programming},
  author={Acciarini, Giacomo and Baydin, At{\i}l{\i}m G{\"u}ne{\c{s}} and Izzo, Dario},
  journal={Acta Astronautica},
  volume={226},
  number={1},
  pages={8},
  year={2025},
  publisher={Elsevier},
  doi={10.1016/j.actaastro.2024.10.063}
}

@article{priestley2026jaxsgp4,
  title={jaxsgp4: GPU-accelerated mega-constellation propagation with batch parallelism},
  author={Priestley, Charlotte and Handley, Will},
  journal={arXiv preprint arXiv:2603.27830},
  year={2026}
}

@misc{mathworks2026aerospace,
  title={Aerospace Toolbox Release R2026a},
  author={{The MathWorks Inc.}},
  year={2026},
  note={Natick, Massachusetts, United States},
  url={https://www.mathworks.com/products/aerospace-toolbox.html}
}

@inproceedings{millour2022mars,
  author    = {Millour, Ehouarn and Forget, Francois and Spiga, Aymeric and
               Pierron, Thomas and Bierjon, Antoine and Montabone, Luca and
               Vals, Margaux and Lef{\`e}vre, Franck and Chaufray, Jean-Yves and
               Lopez-Valverde, Miguel and Gonzalez-Galindo, Francisco and
               Lewis, Stephen and Read, Peter and Desjean, Marie-Christine and
               Cipriani, Fabrice and {MCD Team}},
  title     = {The Mars Climate Database (Version 6.1)},
  booktitle = {Europlanet Science Congress 2022},
  year      = {2022},
  address   = {Granada, Spain},
  note      = {EPSC2022-786},
  doi       = {10.5194/epsc2022-786}
}

@article{taichilang,
author = {Hu, Yuanming and Li, Tzu-Mao and Anderson, Luke and Ragan-Kelley, Jonathan and Durand, Fr{\'e}do},
title = {Taichi: a language for high-performance computation on spatially sparse data structures},
year = {2019},
issue_date = {December 2019},
publisher = {Association for Computing Machinery},
address = {New York, NY, USA},
volume = {38},
number = {6},
issn = {0730-0301},
url = {https://doi.org/10.1145/3355089.3356506},
doi = {10.1145/3355089.3356506},
journal = {ACM Trans. Graph.},
month = nov,
articleno = {201},
numpages = {16}
}

@software{jakob2022mitsuba3,
    title = {Mitsuba 3 renderer},
    author = {Wenzel Jakob and Sébastien Speierer and Nicolas Roussel and Merlin Nimier-David and Delio Vicini and Tizian Zeltner and Baptiste Nicolet and Miguel Crespo and Vincent Leroy and Ziyi Zhang},
    note = {https://mitsuba-renderer.org},
    version = {3.8.0},
    year = 2022,
}

@inproceedings{nvidiaWarp,
author = {Macklin, Miles},
title = {Warp: Differentiable Spatial Computing for Python},
year = {2024},
isbn = {9798400706837},
publisher = {Association for Computing Machinery},
address = {New York, NY, USA},
url = {https://doi.org/10.1145/3664475.3664543},
doi = {10.1145/3664475.3664543},
booktitle = {ACM SIGGRAPH 2024 Courses},
articleno = {24},
numpages = {147},
location = {Denver, CO, USA},
series = {SIGGRAPH '24 Courses}
}

@article{Lee2024AMissions,
    title = {{A comparative study of entry guidance for Mars robotic and human landing missions}},
    year = {2024},
    journal = {Acta Astronautica},
    author = {Lee, Youngro and Lee, Dae Young and Wie, Bong},
    pages = {178--193},
    volume = {215},
    url = {https://www.sciencedirect.com/science/article/pii/S0094576523006148},
    doi = {https://doi.org/10.1016/j.actaastro.2023.11.045},
    issn = {0094-5765}
}

@article{Newbury2024ASimulators,
    title = {{A Review of Differentiable Simulators}},
    year = {2024},
    journal = {IEEE Access},
    author = {Newbury, Rhys and Collins, Jack and He, Kerry and Pan, Jiahe and Posner, Ingmar and Howard, David and Cosgun, Akansel},
    pages = {97581--97604},
    volume = {12},
    publisher = {Institute of Electrical and Electronics Engineers Inc.},
    doi = {10.1109/ACCESS.2024.3425448},
    issn = {21693536},
    arxivId = {2407.05560}
}

@article{Edquist2011AerodynamicsCapsule,
    title = {{Aerodynamics for Mars Phoenix entry capsule}},
    year = {2011},
    journal = {Journal of Spacecraft and Rockets},
    author = {Edquist, Karl T. and Desai, Prasun N. and Schoenenberger, Mark},
    number = {5},
    pages = {713--726},
    volume = {48},
    publisher = {American Institute of Aeronautics and Astronautics Inc.},
    doi = {10.2514/1.46219},
    issn = {15336794}
}

@article{Morton2026Frax:JAX,
    title = {{frax: Fast Robot Kinematics and Dynamics in JAX}},
    year = {2026},
    author = {Morton, Daniel and Pavone, Marco},
    month = {5},
    url = {http://arxiv.org/abs/2604.04310},
    arxivId = {2604.04310}
}

@misc{Bradbury2018JAX:Programs,
    title = {{JAX: composable transformations of Python+NumPy programs}},
    year = {2018},
    author = {Bradbury, James and Frostig, Roy and Hawkins, Peter and Johnson, Matthew James and Katariya, Yash and Leary, Chris and Maclaurin, Dougal and Necula, George and Paszke, Adam and VanderPlas, Jake and Wanderman-Milne, Skye and Zhang, Qiao},
    url = {http://github.com/jax-ml/jax}
}

@incollection{Paszke2019PyTorch:Library,
    title = {{PyTorch: an imperative style, high-performance deep learning library}},
    year = {2019},
    booktitle = {Proceedings of the 33rd International Conference on Neural Information Processing Systems},
    author = {Paszke, Adam and Gross, Sam and Massa, Francisco and Lerer, Adam and Bradbury, James and Chanan, Gregory and Killeen, Trevor and Lin, Zeming and Gimelshein, Natalia and Antiga, Luca and Desmaison, Alban and K{\"{o}}pf, Andreas and Yang, Edward and DeVito, Zach and Raison, Martin and Tejani, Alykhan and Chilamkurthy, Sasank and Steiner, Benoit and Fang, Lu and Bai, Junjie and Chintala, Soumith},
    publisher = {Curran Associates Inc.},
    address = {Red Hook, NY, USA}
}

\end{document}